\documentclass[11pt,a4paper]{article}
\usepackage{jheppub}
\usepackage[normalem]{ulem}
\usepackage[british]{babel}
\usepackage{amsmath}
\usepackage{amsfonts}
\usepackage{amsthm}
\usepackage{slashed}
\usepackage{graphicx}
\usepackage{mathrsfs,bbm}
\usepackage{subfig}
\usepackage{booktabs}
\usepackage[numbers,sort&compress]{natbib}
\usepackage{lscape}%
\usepackage{breqn}%
\usepackage{amsmath,amssymb,textcomp,enumerate,alltt,xspace,multirow}

\usepackage{multicol}
\usepackage{boxedminipage}
\usepackage{comment}
\usepackage{tabularx}
\usepackage{adjustbox}
\usepackage{cleveref}
\allowdisplaybreaks

\usepackage{tikz}
\usetikzlibrary{decorations.pathmorphing}
\usetikzlibrary{decorations.markings}
\usetikzlibrary{calc}
\usetikzlibrary{fit, shapes, tikzmark}

\tikzset{
    vector/.style={decorate, decoration={snake}, draw},
	provector/.style={decorate, decoration={snake,amplitude=2.5pt}, draw},
	antivector/.style={decorate, decoration={snake,amplitude=-2.5pt}, draw},
    fermion/.style={draw=black, postaction={decorate},
        decoration={markings,mark=at position .55 with {\arrow[draw=black]{>}}}},
    fermionx/.style={draw=black, postaction={decorate},
        decoration={markings,mark=at position .55 with {\arrow[draw=black]{<}}}},        
    fermionbar/.style={draw=black, postaction={decorate},
        decoration={markings,mark=at position .55 with {\arrow[draw=black]{<}}}},
    fermionnoarrow/.style={draw=black},
    higgs/.style={draw=blue},
    gluon/.style={decorate, draw=black,
        decoration={coil, amplitude=1.5pt, segment length=3pt}},
    photon/.style={decorate, draw=black,
        decoration={coil, aspect=0,amplitude=1.5pt, segment length=4.5pt}},        
    scalar/.style={dashed,draw=black, postaction={decorate}},
    phi/.style={dashed,draw=red, postaction={decorate}},    
    scalarbar/.style={dashed,draw=black, postaction={decorate},
        decoration={markings,mark=at position .55 with {\arrow[draw=black]{<}}}},
    scalarnoarrow/.style={dashed,draw=black},
    electron/.style={draw=black, postaction={decorate},
        decoration={markings,mark=at position .7 with {\arrow[draw=black]{>}}}},
    positron/.style={draw=black, postaction={decorate},
        decoration={markings,mark=at position .35 with {\arrow[draw=black]{<}}}},        
	bigvector/.style={decorate, decoration={snake,amplitude=4pt}, draw},
}

\usepackage[colorlinks=true]{hyperref}
\usepackage[dvipsnames]{xcolor}
\hypersetup{
colorlinks=true,
linkcolor=blue,
linktocpage=true,
citecolor=violet
}

\usepackage{multirow}
\usepackage{cancel}
\allowdisplaybreaks

\makeatletter
\g@addto@macro\bfseries{\boldmath}
\makeatother

\theoremstyle{remark}

\DeclareMathOperator{\td}{d}
\DeclareMathOperator{\Imm}{Im}
\newcommand{\dlog}{\mathrm{dlog}}
\newcommand{\iu}{\mathrm{i}}

\newcommand{\TOP}[1]{\textsf{#1}}

\newcommand{\mt}{m^2}
\newcommand{\rone}{r_1}

\newcommand{\salamanca}{Departamento de Física Fundamental and IUFFyM, Universidad de Salamanca, \\
Salamanca E-37008, Spain}

\title{Three-loop planar Feynman integrals for \boldmath$e e \to \mu \mu$ and $e \mu \to e \mu$ with one massive internal line}

\author[a,b]{Marco Bonetti}
\author[c]{and William J. Torres~Bobadilla}

\affiliation[a]{Dipartimento di Fisica e Astronomia, Università degli studi di Padova, Via Marzolo~8, I-35131 Padova, Italy}
\affiliation[b]{INFN, Sezione di Padova, Via Marzolo~8, I-35131 Padova, Italy}
\affiliation[c]{\salamanca}

\emailAdd{marco.bonetti.1@unipd.it}
\emailAdd{william.torres@usal.es}

\abstract{%
We present the analytic computation of all three-loop planar master integrals with one massive propagator that enter
the next-to-next-to-next-to-leading-order QED corrections to electron-muon scattering, with the full dependence on the
muon mass. The 153 master integrals satisfy a system of canonical differential equations whose alphabet contains a single
square root and a letter that does not appear at one and two loops. We split the system into small closed subsystems
and, using the symbol, rotate it to graded functions that start at definite transcendental weights. Five
combinations vanish through weight six and are not expected to contribute to the amplitude. We derive adjacency relations among
the letters, fix all boundary constants from regularity conditions, and express the solutions in terms of
Chen iterated integrals and, along a suitable path, of generalised polylogarithms, in the production and
scattering regions. The results agree with
\textsc{AMFlow} and \textsc{FeynTrop}. For phenomenological applications, a numerical integration of the
differential equation in \textsc{Julia} evaluates all integrals to 8--11 digits, typically in a fraction of a second
per phase-space point. The same integrals enter muon-pair production in electron-positron annihilation and the
Abelian-like contributions to top-pair production in quark-antiquark annihilation.}

\begin{document}

\maketitle

\section{Introduction}
\label{sec:introduction}

Precision calculations are an essential tool for interpreting experimental measurements, determining Standard Model parameters, and identifying possible deviations from its predictions across a wide range of energies.
A prime example of precision physics is given by the anomalous magnetic moment of the muon, $a_\mu=(g_\mu-2)/2$, which provides a particularly sensitive low-energy test of the Standard Model. Its prediction combines perturbative QED contributions through five loops~\cite{Aoyama:2012wk}, electroweak corrections~\cite{Gnendiger:2013pva}, non-perturbative hadronic contributions from vacuum polarization (HVP)~\cite{Borsanyi:2020mff,Boccaletti:2024guq} and light-by-light scattering~\cite{Colangelo:2015ama,Aliberti:2025beg}.

The MUonE experiment \cite{CarloniCalame:2015obs,MUonE:2016hru,MUonE:2019qlm} aims to provide an independent determination of the hadronic contributions to the running of the fine structure constant $\alpha$ by measuring the shape of the differential cross section of electron-muon scattering at spacelike momentum transfer. The extraction of such contributions requires relative theoretical uncertainties at the $10\,\mathrm{ppm}$ level or below~\cite{Banerjee:2020tdt}.

At present, fully differential theoretical predictions for electron-muon scattering are available at next-to-leading order (NLO) with exact dependence on both lepton masses~\cite{Alacevich:2018vez}, and analytic two-loop master integrals and amplitudes have been studied in Refs.~\cite{Mastrolia:2017pfy,DiVita:2018nnh,Lee:2019lno,Bonciani:2021okt,Lee:2024jvd,Gerasimov:2025pqf,Gerasimov:2026zmh}. At next-to-next-to-leading order (NNLO), fully differential predictions retain the exact muon-mass dependence, while the electron mass is treated through massification~\cite{Penin:2005eh,Becher:2007cu,Engel:2018fsb,Broggio:2022htr}. Relevant three-loop building blocks include the QED limits of massive vector form factors~\cite{Fael:2022rgm,Fael:2022miw} and four-lepton scattering amplitudes in massless QED~\cite{Crisanti:2026luo}. Further progress requires an exact treatment of the electron mass at NNLO, a consistent matching of fixed-order predictions to resummed soft and collinear radiation~\cite{Price:2025pru}, and the complete computation of next-to-next-to-next-to-leading-order corrections ($\textup{N}^3\textup{LO}$).%Banerjee:2021mty,Mitov:2006xs,

An important step towards the last goal is the determination of the three-loop electron-muon scattering amplitude with full muon-mass dependence. In addition to the available form-factor contributions, this requires the evaluation of massive four-point integrals that are not supplied by the fully massless amplitudes. The broader objective of this programme is to assemble the virtual contributions needed for differential $\textup{N}^3\textup{LO}$ predictions and thereby improve theoretical control over the electron-muon scattering observables used by MUonE. The present work addresses a subset of these missing ingredients: {\it the three-loop planar sectors containing a single massive internal propagator.}

~

In this paper, we analytically compute all master integrals of these sectors, neglecting the electron mass and retaining full dependence on the muon mass. The same integrals enter  the three-loop amplitudes for muon-pair production in electron-positron annihilation and for electron-muon scattering, and we provide them in the physical regions of both processes.
We construct a basis of master integrals whose system of differential equations is written in a canonical form~\cite{Henn:2013pwa}, and we reorganise it in two steps. First, rational linear combinations of the master integrals split the large coupled blocks of the differential equation into small closed subsystems. Second, an analysis of the symbol yields a rational rotation to graded functions, each of which starts at a definite transcendental weight. In this basis, the functions are organised weight by weight, and cancellations among master integrals that would otherwise appear only after their explicit expressions are inserted into the amplitude become manifest~\cite{Chicherin:2021dyp,Gehrmann:2024tds}. Along the way, we study the alphabet in detail: we find a new letter at three loops and derive adjacency restrictions among the letters.

The differential equations are solved in the production region through transcendental weight six in terms of Chen iterated integrals~\cite{Chen:1977oja}, with an alphabet that involves a single square root. Along a suitable integration path, the solutions can be expressed in terms of generalised polylogarithms (GPLs)~\cite{Gehrmann:2001jv,Goncharov:2010jf}, and we determine the integration constants from regularity conditions. Thanks to the grading, we identify five combinations of integrals that vanish through weight six and are not expected to contribute to the amplitude, which reduces the number of functions to be evaluated from 153 to 148. We then continue the solutions from the production region to the scattering regions, and validate them through extensive numerical checks against \textsc{AMFlow}~\cite{Liu:2017jxz,Liu:2022chg} and \textsc{FeynTrop}~\cite{Borinsky:2020rqs,Borinsky:2023jdv}.

The GPL representation for the canonical basis is exact, but its numerical evaluation is expensive. Through weight six, it involves about $3.5\times10^4$ GPLs per phase-space point, whose evaluation takes from minutes to an hour at generic kinematics. For phenomenological applications, we therefore also integrate numerically the differential equations of the graded functions~\cite{Caron-Huot:2014lda}, following~\cite{Pozzoli:2026eiu}, with an in-house implementation in \textsc{Julia}. The integration contour runs through the complex plane from the production region into the scattering regions, so that no separate analytic continuation is needed. We estimate the numerical errors without reference values and benchmark the implementation in the three physical regions, up to their borders. A typical phase-space point takes $0.05$--$0.2\,\mathrm{s}$ on a single core, three to four orders of magnitude less than with GPLs.

These results supply analytic building blocks for the three-loop virtual corrections required by the MUonE precision programme. Their applicability to the crossed pair-production process also makes them relevant to the development of precision
QED predictions for future electron-positron colliders such as the FCC-ee~\cite{Janot:2015gjr,Jadach:2018lwm,Jadach:2019bye}.

~

The paper is organised as follows. We introduce the electron-muon amplitude in \cref{sec:ampli}.
We describe the planar top sectors with one massive propagator, together with their optimised canonical basis, grading of the symbol, and study of the new letter and adjacency relations in \cref{sec:inte}.
In \cref{sec:solution}, we provide a solution of the canonical system in terms of Chen iterated integrals and GPLs. We then discuss how to fix the integration constants, reduce the number of integrals, and transport the solutions from the production region to the scattering regions. We present numerical checks for our expressions.
We discuss the numerical integration of the differential equations in \cref{sec:numerics}, together with estimates of the numerical errors and the performance.
We conclude and outline future research directions in \cref{sec:conclusions}.

~

In the ancillary files on Zenodo~\cite{zenodo}, we provide the definition of the integral family, the canonical basis of master integrals and their differential equation, the rotation to the graded basis, the boundary constants through weight seven, and the functions of the graded basis through weight six as Chen iterated integrals and as GPLs, in the production and scattering regions, together with the first terms of the five functions that vanish through weight six.

\section{Electron-muon amplitude}
\label{sec:ampli}

We consider the pure virtual corrections necessary for the evaluation of the $\textup{N}^3\textup{LO}$ QED corrections to electron-muon scattering. We choose the kinematics as
\begin{align}
    e^+(p_1) \, e^-(p_2) \, \mu^+(p_3) \, \mu^-(p_4) 
    \quad\to\quad 
    0 
    \,,
    \label{eq:ampl}
\end{align}
where the muons $\mu^\pm$ are massive particles with mass $m$ and the electrons $e^\pm$ are considered massless.

The amplitude can be split into gauge-invariant subsets according to the powers of the charges of the two leptons, $Q_e$ and $Q_\mu$~\cite{Banerjee:2020tdt}. At three loops we have
\begin{align}
    \mathcal{A}^{(3)}=\sum_{a+b=8}Q_e^aQ_\mu^b\,\mathcal{A}^{(3)}_{a,b}
    \,,
\end{align}
where closed lepton loops are counted with the charge of their lepton. The integrals with a single massive internal line, considered here, arise in the subset $Q_e^6 Q_\mu^2$. Representative Feynman diagrams are displayed in \cref{fig:diagrams}.

\newcommand{\diag}[1]{\includegraphics[width=0.235\textwidth]{figs/diagrams/#1}}
\begin{figure}[t]
    \centering
    \diag{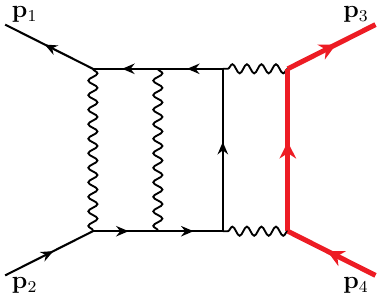}\hspace{0.01\textwidth}
    \diag{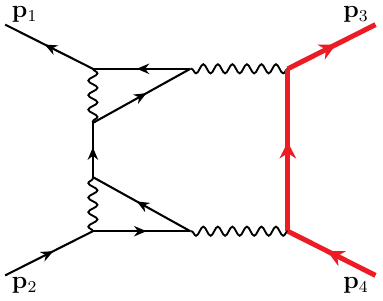}\hspace{0.01\textwidth}
    \diag{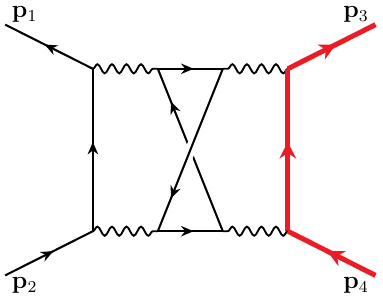}\hspace{0.01\textwidth}
    \diag{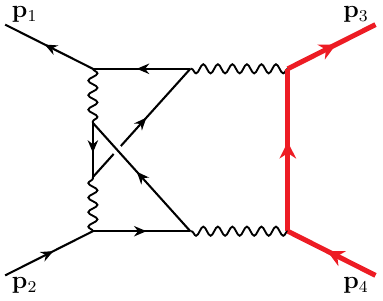}
    \caption{Representative three-loop Feynman diagrams with one massive internal line. Thin black lines: massless electrons; wavy lines: photons; thick red lines: the massive muons.}
    \label{fig:diagrams}
\end{figure}

We consider all momenta incoming, satisfying momentum conservation $p_1+p_2+p_3+p_4=0$ and the kinematic configuration:
\begin{align}
    \begin{gathered}
        p_1^2=p_2^2=0 \,,   
        \qquad \qquad
        p_3^2=p_4^2=m^2\,,
        \\
        s = (p_1+p_2)^2\,, 
        \qquad\quad
        t = (p_2+p_3)^2\,,  
        \qquad\quad
        u = (p_1+p_3)^2\,, 
    \end{gathered}
\end{align}
together with the relation $s+t+u=2 m^2$.

\begin{figure}[t]
    \centering
    \includegraphics[width=0.6\textwidth]{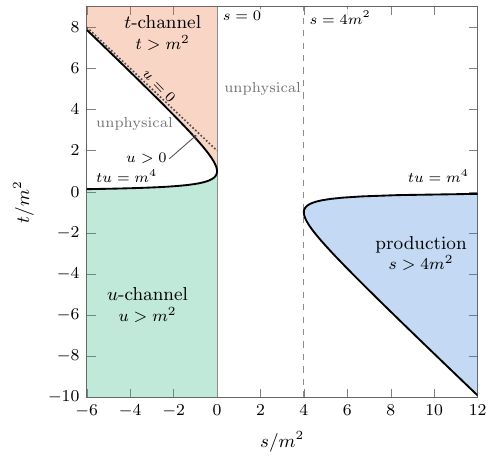}
    \caption{Physical regions in the $(s,t)$ plane. Black: the Gram curve $tu=m^4$, which bounds all three regions; thin lines: $s=0$ and $s=4m^2$. Dotted: $u=0$. In the $t$-channel region $u>0$ in the thin strip between $u=0$ and the Gram curve, while $u<0$ in the rest.}
    \label{fig:regions}
\end{figure}

We are interested in calculating the scattering amplitudes directly in the relevant physical region, depending on the configuration of the external momenta. To do so, we construct the Gram determinant
\begin{align}
    s (t u - m^4) \geq 0
    \,,
\end{align}
which, together with the $s=0$ line, bounds three physical regions (see \cref{fig:regions}):
\begin{enumerate}
    \item $s$-channel production, $e^+ \, e^- \,\to\, \mu^+ \, \mu^-$ with incoming $p_1$ and $p_2$: 
    \begin{align}
        s>4m^2
        \qquad\quad
        t,u<0
        \qquad\quad
        tu>m^4
        \,.
    \end{align}
    \item $t$-channel scattering, $e^- \, \mu^+ \,\to\, e^- \, \mu^+$ with incoming $p_2$ and $p_3$: 
    \begin{align}
        t>m^2
        \qquad\quad
        -\frac{(t-m^2)^2}{t}<s<0
        \qquad\quad
        2m^2-t<u<\frac{m^4}{t}
        \,.
    \end{align}
    \item $u$-channel scattering, $e^+ \, \mu^+ \,\to\, e^+ \, \mu^+$ with incoming $p_1$ and $p_3$ (i.e.\ the same as for the $t$-channel scattering but with $t$ and $u$ exchanged):
    \begin{align}
        u>m^2
        \qquad\quad
        -\frac{(u-m^2)^2}{u}<s<0
        \qquad\quad
        2m^2-u<t<\frac{m^4}{u}
        \,.
    \end{align}
\end{enumerate}

\section{Canonical differential equations for three-loop planar integrals}
\label{sec:inte}

\subsection{Definition of the integrals}

\newcommand{\topo}[2]{\subfloat[#2]{\includegraphics[scale=0.55]{figs/topos/PL0_#1}}}
\begin{figure}[tbp]
\centering
\topo{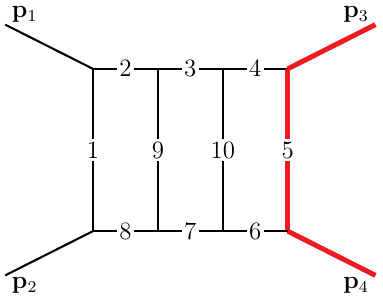}{1023: 85 (5)}\hfill\topo{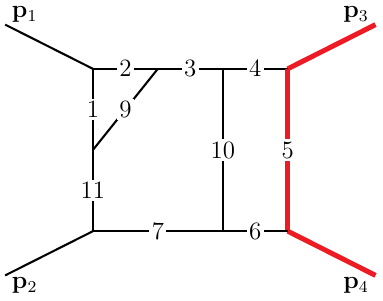}{1919: 61 (0)}\hfill\topo{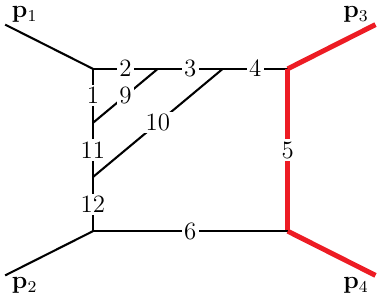}{3903: 26 (0)}\hfill\topo{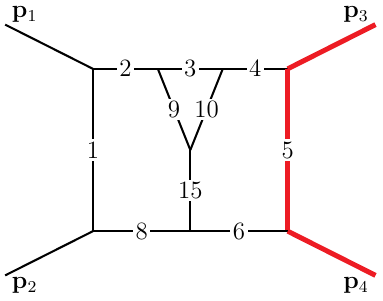}{17343: 108 (0)}
\\[8pt]
\topo{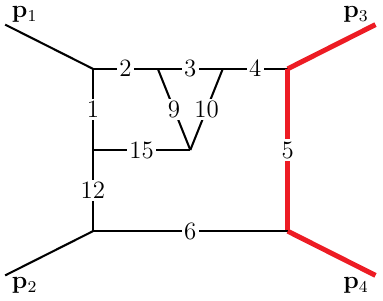}{19263: 44 (0)}\qquad\topo{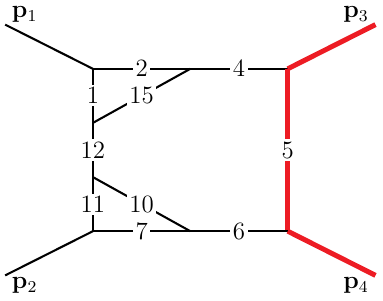}{20091: 21 (0)}\qquad\topo{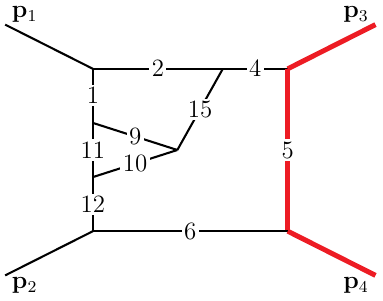}{20283: 44 (0)}
\caption{
The seven ten-propagator sectors. The number on each line is its propagator in \cref{tab:PL_fam}. 
Below each graph: the number of MIs and in brackets those of the top sector~itself. 
}
\label{fig:topos}
\end{figure}

\begin{table}
    \centering
    \begin{tabular}{cl@{\qquad\qquad}cl@{\qquad\qquad}cl}
        \toprule
        Den.  &\TOP{PL}&Den.    &\TOP{PL}&Den.   &\TOP{PL} \\
        \midrule
        $D_1$ & $k_1^2$ & $D_6$ & $(k_3-p_2)^2$ & $D_{11}$ & $k_2^2$\\
        $D_2$ & $(k_1+p_1)^2$ & $D_7$ & $(k_2-p_2)^2$ & $D_{12}$ & $k_3^2$\\
        $D_3$ & $(k_2+p_1)^2$ & $D_8$ & $(k_1-p_2)^2$ & $D_{13}$ & $(k_1+p_1+p_3)^2$\\
        $D_4$ & $(k_3+p_1)^2$ & $D_9$ & $(k_1-k_2)^2$ & $D_{14}$ & $(k_2+p_1+p_3)^2$\\
        $D_5$ & $(k_3+p_1+p_3)^2-m^2$ & $D_{10}$ & $(k_2-k_3)^2$ & $D_{15}$ & $(k_3-k_1)^2$\\
        \bottomrule
    \end{tabular}
    \caption{Propagators $D_i$ of the planar family \TOP{PL}.}
    \label{tab:PL_fam}
\end{table}

In this work, we begin by considering the complete set of planar families.
Their definition is given in \cref{tab:PL_fam}. In details, we use a single integral family with 15 propagators (labelled as \TOP{PL}) and consider the independent 10-propagator top sectors depicted in \cref{fig:topos} that appear in the calculation of the amplitude~\eqref{eq:ampl}. We regularise Feynman integrals in $D=4-2\varepsilon$ dimensions and adopt the normalisation
\begin{align}
    \TOP{PL}[a_1,\dots,a_{15}]  &= 
    e^{3\varepsilon\gamma_{\text{E}}}\,
    \left({m^{2}}\right)^{3\epsilon}\,
    \int
    \prod_{\ell=1}^3
    \frac{\td^{D}k_{\ell}}{\iu\pi^{D/2}}
    \prod_{i=1}^{r}\frac{1}{D_{i}^{a_{i}}}
    \,.
    \label{eq:Feyn_int}
\end{align}
Here, $D_i$ denote loop and auxiliary propagators, whose powers $a_i$, according to the sector, can take positive or negative integer values, respectively.

To evaluate these integrals, we follow the standard approach for the analytic computation of multi-loop Feynman integrals using differential equations. After differentiating w.r.t.\ $s$, $u$, and $m^2$, we employ integration-by-parts (IBP) identities to reduce the integrals to a minimal set of master integrals (MIs). Although \cref{fig:topos} shows the number of MIs associated with each 10-propagator sector, we construct a complete system of differential equations (DEs) that accounts for all sectors. The complete set comprises 153 MIs.

\subsection{Canonical basis}
\label{sec:can_basis}

We are interested in finding canonical differential equations for the entire set of MI:
\begin{align}
    \td \vec{J}(\vec{x};\epsilon) & =\epsilon\,\td\!\tilde{A}\,\vec{J}(\vec{x};\epsilon)
    =\epsilon\left[\sum_{i}\mathbb{A}_i\,\dlog(\alpha_i)\right] \vec{J}(\vec{x};\epsilon)
    \,,
    \label{eq:deq}
\end{align}
with $\vec{x}={s,u,m^2}$. Here, the matrices $\mathbb{A}_i$ are rational, while $\vec{\alpha}$ denotes the complete kinematic alphabet, which will be presented below. Each canonical integral $J_i$ is expressed as a linear combination of the integrals~\eqref{eq:Feyn_int} with algebraic prefactors. The integrals are normalised such that the vector $\vec{J}$ starts at $\mathcal O(\epsilon^0)$,
\begin{align}
    \vec{J}\left(\vec{x};\epsilon\right)&=\sum_{k=0}^{\infty}\epsilon^{k}\,\vec{J}^{\left(k\right)}(\vec{x})\,.
    \label{eq:k_fold_ite}
\end{align}

To find the canonical basis we profit as much as possible from the \textsc{Mathematica} package \textsc{DlogBasis}~\cite{Henn:2020lye}, which performs a study at integrand level to extract linear combinations of Feynman integrals that admit a $\dlog$ representation in four dimensions. We parametrise the loop momenta as
\begin{align}
    k_\ell^\mu=a_\ell\,p_1^\mu+b_\ell\,p_2^\mu+c_\ell\,\varepsilon_{12}^\mu+d_\ell\,\varepsilon_{21}^\mu
    \,,\qquad
    \textup{with }\varepsilon_{ij}^\mu=\frac{1}{2}\langle i|\gamma^\mu|j]
    \,,
    \label{eq:decomp}
\end{align}
in terms of the variables $\{a_\ell,b_\ell,c_\ell,d_\ell\}$, $\ell=1,2,3$, with four-dimensional momenta in the spinor-helicity formalism~\cite{Kleiss:1985yh,Dixon:2013uaa}, such that $p_i\cdot\varepsilon_{ij}=p_i\cdot\varepsilon_{ji}=0$ and $\varepsilon_{12}\cdot\varepsilon_{21}=-s/2$ for $i,j=1,2$ and $i\ne j$. Decomposing $p_3$ in the same basis fixes the product
\begin{align}
    (2p_3\cdot\varepsilon_{12})\,(2p_3\cdot\varepsilon_{21})=tu-m^4
    \,,
\end{align}
which allows us to eliminate $p_3\cdot\varepsilon_{12}$. The product $p_3\cdot\varepsilon_{21}\propto\langle2|p_3|1]$ is a little-group phase, not a function of $s$, $u$ and $m^2$, and it cancels in the $\dlog$ integrands. Hence, we set $p_3\cdot\varepsilon_{21}=1$ from the very beginning.

Because \textsc{DlogBasis} computes the leading singularities by iterated residues, one variable at a time, and square roots appear along the way, the computational cost heavily depends on the order of the variables. We therefore ran every sector with twelve orders of the variables: the $3!$ orders of the three loop momenta, each with the four variables of every loop momentum in the order $\{a_\ell,b_\ell,c_\ell,d_\ell\}$ or in the reverse order $\{d_\ell,c_\ell,b_\ell,a_\ell\}$, and kept the first that finished. This gave a total of 134 independent $\dlog$ integrands, which are single integrals or combinations, with 7 to 10 propagators.

To complete the basis, we include 17 single integrals with a squared propagator, in the sectors with four to six propagators, which contain tadpole, bubble, or sunrise sub-loops~\cite{Flieger:2022xyq}. With a suitable $\epsilon$-dependent normalisation, these integrals are canonical from the outset. Their construction was inspired by the pre-canonical basis of~\cite{Mastrolia:2017pfy}. The remaining two MIs are obtained by rotating these integrals into a canonical form with \textsc{Canonica}~\cite{Meyer:2016slj,Meyer:2017joq}. 

The candidates are reduced with IBP identities generated with \textsc{LiteRed}~\cite{Lee:2012cn} and solved with \textsc{FiniteFlow}~\cite{Peraro:2019svx}. We reconstruct the partial differential equations, $\partial\vec{J}/\partial x = \epsilon A_x\,\vec{J}$,  and fit it to the letters of the kinematic alphabet
\begin{multline}
    \vec{\alpha}  =\Big\{
    \mt\,, 
    s\,,
    u\,,
    4\mt-s\,,
    \mt-u\,,
    \mt-t\,,
    \\
    m^4-tu\,,
    \frac{2\mt-\rone-s}{2\mt+\rone-s}\,,
    \frac{u-t-\rone}{u-t+\rone}\,,
    \mt s+(\mt-u)^2 \Big\}
    \,,
    \label{eq:alpha}
\end{multline}
where
\begin{align}
    r_1 = \sqrt{s}\sqrt{s-4\mt}
    \,,
\end{align}
to construct the canonical differential equation~\eqref{eq:deq}. It is worth noticing that $r_1$ is directly related to the relative velocity between the massive particles.

All but the last letter of \cref{eq:alpha} appear already in the canonical differential equations of the one- and two-loop integrals with one massive line for electron-muon scattering~\cite{Mastrolia:2017pfy,Bonciani:2021okt} (including crossing), while the last letter appears in this integral family for the first time, specifically in the sub-sectors of the ten-propagator sector 20091 of \cref{fig:topos}. We discuss its origin, and whether automated tools find it, in \cref{sec:newletter}.

\subsection{Closed subsystems of master integrals}
\label{sec:flag_basis}

\begin{figure}
    \centering
    \subfloat[Basis $\vec{J}$. Size of the largest coupled block:~113.\label{fig:closed_J}]{\includegraphics[scale=0.85]{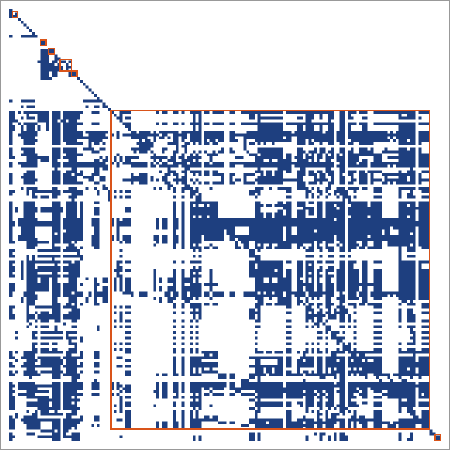}}
    \hfill
    \subfloat[Basis $\vec{g}$. Size of the largest coupled block:~6.\label{fig:closed_g}]{\includegraphics[scale=0.85]{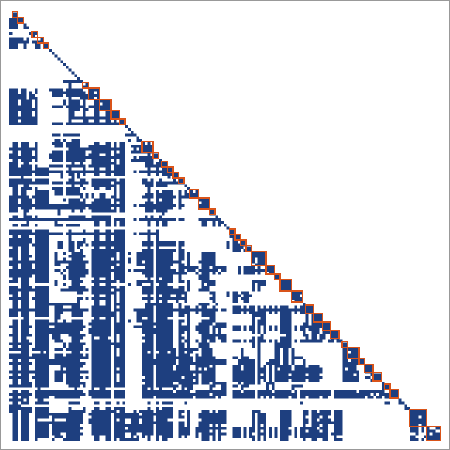}}
    \caption{Visual representation of the differential equations before (left) and after (right) adapting the basis to smaller closed subsystems of MIs. In both panels the basis is ordered so that the coupled blocks (framed) are contiguous and each depends only on earlier ones.}
\end{figure}

Since the $\dlog$ integrals involve combinations of integrals from different sectors, the complete canonical differential equation~\eqref{eq:deq} couples MIs across sectors, thereby spoiling the usual sector-by-sector block structure. Even after optimally ordering the MIs, such that each block of mutually coupled integrals depends only on preceding blocks, one large coupled block of 113 MIs remains, spanning sectors with five to ten propagators (see \cref{fig:closed_J}). While this poses no limitation for obtaining analytic results, a decomposition into smaller blocks is more convenient for the numerical evaluation of the integrals.

Using only the matrices $\mathbb{A}_i$ entering the canonical differential equation, we achieve a further decoupling through a constant change of basis, $\vec{g}(\vec{x};\epsilon)=\mathbb{B}\,\vec{J}(\vec{x};\epsilon)$, where $\mathbb{B}$ is a matrix of rational numbers. In particular, for a linear combination $c\cdot\vec{J}$, with $c$ a constant row vector, we have
\begin{align}
    \td(c\cdot\vec{J}(\vec{x};\epsilon)) &=\epsilon\left[\sum_{i}(c\,\mathbb{A}_i)\,\dlog(\alpha_i)\right]\cdot \vec{J}(\vec{x};\epsilon)
    \,.
\end{align}
The row vector $c\,\mathbb{A}_i$ collects the coefficients of $\dlog(\alpha_i)$: the derivative of $c\cdot\vec J$
involves the masters only through the combinations $(c\,\mathbb{A}_i)\cdot\vec J$. Differentiating these again
produces $(c\,\mathbb{A}_i\mathbb{A}_j)\cdot\vec J$, and so on. The smallest closed subsystem containing $c\cdot\vec J$
therefore consists of the combinations $v\cdot\vec J$, with $v$ in the span of the row vectors
\begin{align}
    c\,,\qquad c\,\mathbb{A}_{k_1}\,,\qquad c\,\mathbb{A}_{k_1}\mathbb{A}_{k_2}\,,\qquad \dots\,,\qquad
    k_j\in\{1,\dots,10\}\,,
    \label{eq:closed_span}
\end{align}
i.e.\ in the smallest space of row vectors that contains $c$ and is mapped into itself by all $\mathbb{A}_i$ acting
from the right. Since the $\mathbb{A}_i$ are constant, this space follows from linear algebra alone, and its
dimension is the number of functions in the subsystem.

For the 153 coupled MIs in $\vec{J}$, these closed subsystems contain between 1 and 85 elements. Adding the masters one at a time, in order of increasing size of their closed subsystems, yields a flag of 72 nested closed subsystems. The matrix $\mathbb{B}$ collects, level by level, the new functions introduced by each subsystem. Whenever possible, these functions are chosen to be MIs themselves, which is the case for 117 of the 153 elements of $\vec{g}$. The remaining 36 are linear combinations of MIs with rational coefficients, spanning the additional directions of the subsystems. In this basis, the system becomes block lower-triangular, with no coupled block containing more than six functions (see \cref{fig:closed_g}).

\subsection{Symbol and grading of the basis}
\label{sec:grad_basis}

To gain insight into the structure of the differential equations and determine at which order the various letter (integration kernels) first appear, we study the symbol of the canonical basis $\vec{J}^{\left(k\right)}\left(\vec{x}\right)$~\cite{Goncharov:2010jf},
\begin{align}
    \mathcal{S}\left[\vec{J}^{\left(k\right)}\left(\vec{x}\right)\right] & =\sum_{i_{1},\dots,i_{k}=1}^{10}
    \mathbb{A}_{i_{k}}\cdots \mathbb{A}_{i_{1}}\,\vec{J}^{\left(0\right)}\,\alpha_{i_{1}}\otimes\dots\otimes\alpha_{i_{k}}\,,
    \label{eq:symbol}
\end{align}
where $\mathbb{A}_i$ denotes the matrix associated with the letter $\alpha_i$ in the differential equation~\eqref{eq:deq}. The symbol is therefore recursively constructed in terms of $k$-fold tensor products.

Notice that the construction of the symbol only requires the weight-zero vector $\vec{J}^{(0)}$, which is constant. In this family the first entries can only be the scale $\alpha_1=m^2$ and the thresholds of the planar channels, $\alpha_2=s$ and $\alpha_5=m^2-u$. We therefore impose the first-entry condition $\mathbb{A}_i\vec{J}^{(0)}=0$ for $i\in\{3,4,6,\dots,10\}$, which leaves a two-dimensional space of solutions. One order higher, we require that at fixed $s>0$ the weight-two functions are regular where $\alpha_{10}$ vanishes. This happens at two complex-conjugate points, $u_\pm=m^2\pm \iu\,m\sqrt{s}$, which lie away from the $u$-channel cut and both carry the residue $\mathbb{A}_{10}$. The letters $\alpha_1$ and $\alpha_2$ take the same values at both points, whereas for $\alpha_5$ we have $\log[(m^2-u_+)/(m^2-u_-)]=\pm \iu\pi$. Therefore, taking the difference between the two regularity conditions gives $\mathbb{A}_{10}\mathbb{A}_{5}\vec{J}^{(0)}=0$. This fixes one of the two remaining coefficients, leaving $\vec{J}^{(0)}$ determined up to an overall normalisation. We fix this normalisation using a known integral, given by the product of a one-loop massive tadpole and a two-loop massless sunrise, see \cref{eq:sunrise_tadpole}.

Owing to the symbol, we organise the canonical integrals by the transcendental weight at which they start~\cite{Chicherin:2021dyp,Gehrmann:2024tds}. 
This classification is performed directly in the basis $\vec{g}$. 
At each weight, we identify the linear relations among the integrals and use them to construct a rational change of basis,
$\vec{W}(\vec{x};\epsilon)=\mathbb{G}\,\vec{g}(\vec{x};\epsilon)$, 
such that the symbol of each basis element starts at a definite weight. Once the boundary constants of \cref{sec:boundaries} are included, a function can start at a lower weight than its symbol (\cref{sec:grading_functions}). We denote by $W_{i_k}$ the graded functions that start at weight $k$ as functions, whose expansion is
\begin{align}
W_{i_k}(\vec{x};\epsilon)=\sum_{k'= k}^{6}\epsilon^{k'}w_{i_k}^{(k')}(\vec{x})\,.
\end{align}
The number of integrals whose symbol starts at weight $k$ is $r_k-r_{k-1}$, where $r_k$ denotes the dimension of the span of all $\mathbb{A}_{i_n}\cdots \mathbb{A}_{i_1}\vec{g}^{(0)}$ with $n\le k$. At weight $k$ we look for relations only among the combinations that still vanish below $k$, and among those we eliminate in the order of increasing number of propagators. This makes the counts minimal and $\mathbb{G}\mathbb{B}$ unitriangular when the masters $J_i$ are sorted by their number of propagators. Each graded function is one master minus a combination of masters with fewer propagators or with the same number.

\begin{table}[t]
    \centering
    \begin{tabular}{ccc ccc ccc}
        \toprule
 & & & \multicolumn{3}{c}{Symbol} & \multicolumn{3}{c}{Function}\\
\cmidrule(lr){4-6}\cmidrule(lr){7-9}
$k$ & Letters & $\dim V_k$ & $\vec{J}\quad$ & $\vec{g}\quad$ & $\vec{W}\quad$ & $\vec{J}\quad$ & $\vec{g}\quad$ & $\vec{W}\quad$\\
\midrule
0 & ---               & 1   & 44 & 54 & 1  & 44 & 54 & 1\\
1 & $\alpha_1,\alpha_2,\alpha_5$    & 3   & 3  & 3  & 2  & 3  & 3  & 2\\
2 & $\alpha_3,\alpha_8$         & 7   & 10 & 14 & 4  & 37 & 36 & 61\\
3 & $\alpha_4,\alpha_7,\alpha_9$     & 16  & 11 & 10 & 9  & 17 & 15 & 20\\
4 & $\alpha_6,\alpha_{10}$      & 39  & 32 & 32 & 23 & 23 & 23 & 16\\
5 & ---               & 78  & 26 & 18 & 39 & 17 & 13 & 23\\
6 & ---               & 120 & 15 & 11 & 42 & 12 & 9  & 25\\
        \midrule
$>6$ &                &     & 12 & 11 & 33 & 0  & 0  & 5\\
        \bottomrule
    \end{tabular}
    \caption{Letters first appearing at weight~$k$, dimension of the space of weight-$k$ symbols, and number of integrals that start at weight~$k$, for the symbol and for the function, in the basis of masters $\vec{J}$, $\vec{g}$, and $\vec{W}$. The function counts use the boundary constants; the row~"$>6$" counts the combinations that vanish through weight six.}
    \label{tab:symbols}
\end{table}

Furthermore, the symbol provides direct information on the transcendental weight at which each letter first appears and the weight at which the symbol of each integral becomes non-vanishing. We carry out this analysis for three different bases: the MIs $\vec{J}$ of \cref{sec:can_basis}, the basis $\vec{g}$ adapted to the flag of closed subsystems of \cref{sec:flag_basis}, and the graded basis $\vec{W}$ constructed in this section. For each weight $k$, \cref{tab:symbols} reports the letters that first appear, the number of independent symbols, and the number of integrals in each basis whose symbols start at that weight. In the graded basis, 33 of the 153 integrals have vanishing symbols up to and including weight six. This does not imply that these integrals themselves vanish. Rather, the symbol map sends to zero every term of the form $\text{(constant) $\times$ (lower weight)}$. Up to weight six, these 33 integrals consist entirely of such contributions, and 25 independent combinations among them have vanishing symbols at every weight.

Finally, \cref{tab:symbols} also reports the transcendental weight at which the integrals themselves first become non-vanishing. Determining this requires knowledge of the boundary constants, which we discuss in the following section. We anticipate that 28 of the 33 integrals in the graded basis are non-zero by weight six and refer the reader to \cref{sec:grading_functions} for further discussion.

\subsection{Adjacency restrictions}
\label{sec:adjacency}

The differential equation also restricts which letters can appear next to each other in the iterated integrals, as in the adjacency conditions inspired by cluster algebras~\cite{Chicherin:2020umh}. From \cref{eq:symbol}:
\begin{align}
    \mathbb{A}_b\cdot\mathbb{A}_a=0
    \qquad\Longrightarrow\qquad
    \cancel{\dots\otimes\alpha_a\otimes\alpha_b\otimes\dots}
    \label{eq:adjrule}
\end{align}
at any order in $\epsilon$, i.e.\ $\alpha_b$ never directly follows $\alpha_a$. Since these relations hold for all master integrals at symbol and function level at every order in $\epsilon$, they also hold for any amplitude computed from them and, as in bootstrap approaches~\cite{Dixon:2022rse,Henn:2024ngj}, they reduce the space of functions that can appear and the size of the ansatz for related quantities with the same alphabet, such as other integral families or higher-loop corrections. The number of such conditions depends on the choice of letters, and more of them can become manifest after a change of letters~\cite{Dixon:2022rse,Aliaj:2024zgp}.

Setting $\mt=1$ (cf.\ \cref{eq:Feyn_int}), we replace the remaining nine letters by
\begin{align}
    \begin{aligned}
        &  \beta_1=\frac{s}{(1-u)^2}\,,
        && \beta_2=u\,,
        && \beta_3=4-s\,,
        && \beta_4=1-u\,,
        \\
        &  \beta_5=1-t\,,
        && \beta_6=\frac{1-tu}{s\,(1-u)}\,,
        && \beta_7=\alpha_8\,,
        && \beta_8=\alpha_8\,\alpha_9\,,
        && \beta_9=\frac{(1-u)^2\,\alpha_{10}}{s}\,.
    \end{aligned}
    \label{eq:beta}
\end{align}
Using these letters, 21 ordered pairs never appear:
\begin{alignat}{2}
    &\cancel{\beta_a\otimes\beta_b}\,,\qquad && a\neq b\,,\ a,b\in\{2,3,5,9\}\,,
    \notag\\
    &\cancel{\beta_9\otimes\beta_b}\,,\quad\cancel{\beta_b\otimes\beta_9}\,,\qquad && b\in\{4,7,8\}\,,
    \notag\\
    &\cancel{\beta_2\otimes\beta_7}\,,\quad\cancel{\beta_7\otimes\beta_2}\,,
    \notag\\
    &\cancel{\beta_9\otimes\beta_1}\,,
    \label{eq:adj}
\end{alignat}
against 16 with the alphabet~\eqref{eq:alpha}.

The remaining relations are linear, and we write them in terms of the matrices of the new letters (indicated as $\mathbb{B}$), which are related to the matrices $\mathbb{A}$ of the differential equation~\eqref{eq:deq} via:
\begin{align}
    \mathbb{B}_1=\mathbb{A}_2+\mathbb{A}_7+\mathbb{A}_{10}\,,\qquad
    \mathbb{B}_4=2\mathbb{A}_2+\mathbb{A}_5+3\mathbb{A}_7\,,\qquad
    \mathbb{B}_7=\mathbb{A}_8-\mathbb{A}_9\,,
    \label{eq:Bmat}
\end{align}
and $\mathbb{B}_i=\mathbb{A}_{i+1}$ otherwise. The pairs~\eqref{eq:adj} are the products $\mathbb{B}_b\cdot\mathbb{B}_a$ that vanish, as in~\eqref{eq:adjrule}.

Two more relations among products of two matrices hold,
\begin{align}
    [\mathbb{B}_1,\mathbb{B}_3]=0\,,\qquad
    \mathbb{B}_5\cdot(2\mathbb{B}_7+3\mathbb{B}_8)=(2\mathbb{B}_7+3\mathbb{B}_8)\cdot\mathbb{B}_5=0\,,
    \label{eq:adj2extra}
\end{align}
which follow neither from~\cref{eq:adj} nor from the integrability of the differential equation. Explicitly, these relations mean that in the symbol $\beta_1$ and $\beta_3$ appear next to each other only in the combination $\beta_1\otimes\beta_3+\beta_3\otimes\beta_1$, and that next to $\beta_5$, on either side, $\beta_7$ and $\beta_8$ appear only in the combination $\beta_7^3/\beta_8^2$.

As in~\cite{Dixon:2022rse}, there are also restrictions on triples of letters that do not follow from those on pairs. There are 19 independent ones. Seven of them fix both outer letters,
\begin{alignat}{2}
    &\cancel{\beta_a\otimes\beta_8\otimes\beta_a}\,,\qquad a\in\{2,3,5\}\,,
    \notag\\
    &\cancel{\beta_3\otimes\beta_7\otimes\beta_3}\,,
    \notag\\
    &\mathbb{B}_9\cdot(\mathbb{B}_6-8\,\mathbb{B}_9)\cdot\mathbb{B}_9=0\,,
    \notag\\
    &\mathbb{B}_9\cdot(\mathbb{B}_6+\mathbb{B}_9)\cdot\mathbb{B}_6=0\,,\qquad\qquad
    \mathbb{B}_6\cdot(\mathbb{B}_6+\mathbb{B}_9)\cdot\mathbb{B}_9=0\,.
    \label{eq:adj3}
\end{alignat}
Eight more fix only one of the outer letters, for example, with $Q=\mathbb{B}_3\cdot\mathbb{B}_6+\mathbb{B}_6^2-\mathbb{B}_8^2$,
\begin{align}
    &\mathbb{B}_3\cdot[\mathbb{B}_7,\mathbb{B}_8]=0\,,
    \notag\\
    &\mathbb{B}_3\cdot Q=0\,, \qquad\qquad
    Q\cdot\mathbb{B}_3=0\,.
\end{align}
The remaining four fix neither of the outer letters. One of them is
\begin{align}
    \mathbb{B}_6\cdot\mathbb{B}_8\cdot\mathbb{B}_6-\mathbb{B}_8^3 = 0\,.
\end{align}
The eight relations that are not displayed here are given in appendix~\ref{app:adjacency}.

\subsection{The new letter}
\label{sec:newletter}

\begin{figure}[t]
    \centering
    \subfloat[$J_{136}$, sector $18003$]{\includegraphics[scale=0.55]{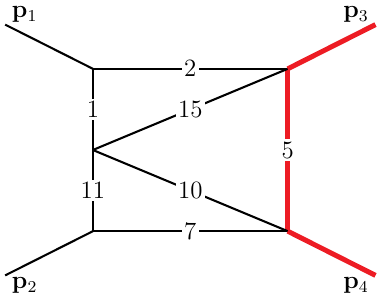}\label{fig:newletter_a}}
    \hspace{0.08\textwidth}
    \subfloat[$J_{91}$, sector $18011$]{\includegraphics[scale=0.55]{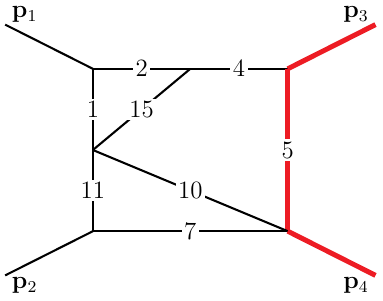}\label{fig:newletter_b}}
    \caption{The integrals of $J_{136}$ and $J_{91}$, both in the top sector $20091$. $J_{91}$ reduces on the maximal cut to the two master integrals of sector $18003$.}
    \label{fig:newletter}
\end{figure}

Compared to the one- and two-loop integrals, a new letter appears:
\begin{align}
    \alpha_{10}=\mt s+(\mt-u)^2
    \,.
\end{align}
We find that it is related to a single integral, depicted in \cref{fig:newletter_a}:
\begin{align}
    J_{136}=\epsilon^6\,s\;\TOP{PL}[1,1,0,0,1,0,1,0,0,1,1,0,0,0,1]
    \,,
\end{align}
which belongs to the top sector $20091$. We reach this conclusion by noting that the matrix $\mathbb{A}_{10}$ has rank $1$, and therefore a rotation of the complete set of integrals can be performed such that only $J_{136}$ displays a dependence on $\alpha_{10}$. We illustrate this by considering the integral of \cref{fig:newletter_b}, which also belongs to the top sector $20091$,
\begin{align}
    J_{91}=\epsilon^6\,s\,(\mt-u)\;\TOP{PL}[1,1,0,1,1,0,1,0,0,1,1,0,0,0,1]
    \,.
\end{align}
Its differential equation contains $\alpha_{10}$ explicitly, but this dependence is removed by the rotation
\begin{align}
    J_{91}\ \to\ J_{91}+J_{136}
    \,.
\end{align}
The same holds for three other integrals, two with eight propagators and one with nine.

Let us remark that the sector $18011$ has no master integrals of its own, so $J_{91}$ reduces to the two master integrals of sector $18003$ and to integrals with fewer propagators. Hence, on the maximal cut of sector $18003$, the differential equation of $J_{136}$ and $J_{91}+J_{136}$ reads
\begin{align}
    \begin{aligned}
        \td\begin{pmatrix}J_{136}\\ J_{91}+J_{136}\end{pmatrix}
        ={}&\epsilon\left[
        \begin{pmatrix}3&0\\6&-3\end{pmatrix}\dlog\,\alpha_2
        +\begin{pmatrix}0&0\\6&-6\end{pmatrix}\dlog\,\alpha_5\right.
        \\
        &\left.{}+\begin{pmatrix}-2&1\\-6&3\end{pmatrix}\dlog\,\alpha_7
        +\begin{pmatrix}-1&-1\\0&0\end{pmatrix}\dlog\,\alpha_{10}
        \right]
        \begin{pmatrix}J_{136}\\ J_{91}+J_{136}\end{pmatrix}
        \,.
        \end{aligned}
    \label{eq:cut18003}
\end{align}

The letter $\alpha_{10}$ can also be obtained from the Baikov representations of the sector $18003$. On the one hand, \textsc{BaikovLetter} \cite{Jiang:2024eaj}, which is based on the standard Baikov representation, gives the rational letters $\alpha_1,\dots,\alpha_7$, but not $\alpha_{10}$ for this sector, and it does not find $\alpha_{10}$ on the top sector $20091$ either. On the other hand, \textsc{SOFIA}~\cite{Correia:2025wtb}, which uses the loop-by-loop Baikov representation, can find it, but its result depends on the choice of loop momenta. A choice consists of the three lines that carry the loop momenta, such that the other four lines form a spanning tree of the graph and all momenta follow from momentum conservation, and of the order in which the three loops are integrated. The graph of the sector $18003$ has 21 spanning trees, and each set of loop lines can be integrated in $3!=6$ orders, which gives 126 choices.

In \textsc{SOFIA}, the choice is passed as the ordered list \texttt{LoopEdges}. Running it on the maximal cut of sector $18003$ with all 126 lists, we find $\alpha_{10}$ in 51 cases. What matters most is the first loop, closed by the first loop line and the tree: the letter appears in all 24 cases where this loop is the massive triangle
$\{5,10,15\}$, and in none of the 42 where it is not a triangle. If it is one of the massless triangles, $\{1,2,15\}$ or $\{7,10,11\}$, the letter appears in 27 of the 60 cases: always when the other massless triangle comes second (18 cases), and in 9 of the remaining 42. By default, \textsc{SOFIA} takes the list $(7,5,1)$, which puts the massive triangle between the two massless ones and misses the letter; it also misses it when run on the top sector $20091$ with its subsectors. 

Finally, the new letter appears for the first time at transcendental weight four, which is also the weight at which $J_{136}$ itself starts. Explicitly,
\begin{align}
    \mathcal{S}\left(J_{136}\right)\Big|_{\epsilon^4}=
    -\,\beta_1\otimes\beta_1\otimes\beta_1\otimes\alpha_{10}+\dots
    \,,
\label{eq:a10_symbol}
\end{align}
with ellipses corresponding to terms without $\alpha_{10}$.

\section{Solution of Feynman integrals in terms of Chen iterated integrals}
\label{sec:solution}

In this section, we present the analytic solution of the canonical differential equations through transcendental weight six. We first determine the complete set of canonical master integrals $\vec{J}$ and a posteriori transform the results into the graded basis $\vec{W}$. The transcendental functions $\vec{J}^{(k)}(\vec{x})$ are obtained recursively, weight by weight, by integrating the differential equations. At transcendental weight $k$, the solution takes the form
\begin{align}
    \vec{J}^{\left(k\right)}\left(\vec{x}\right) & =\vec{J}^{\left(k\right)}\left(\vec{x}_{0}\right)+\int_{\gamma}\mathrm{d}\tilde{A}\,\vec{J}^{\left(k-1\right)}\left(\vec{x}\,'\right)
    \,.
    \label{eq:k_fold_chen}
\end{align}
Here $\vec{J}^{\left(k\right)}\left(\vec{x}_{0}\right)$ are the boundary values at the base point $\vec{x}_0$, and $\gamma$ is a path connecting the base point and another point $\vec{x}$. These integrals $\vec{J}^{\left(k\right)}(\vec{x})$ can be formally written as
\begin{align}
    \vec{J}^{\left(k\right)}\left(\vec{x}\right) & =\sum_{k'=0}^{k}\,\,\sum_{i_{1},\dots,i_{k'}=1}^{10}
    \mathbb{A}_{i_{k'}}\cdots \mathbb{A}_{i_{1}}\,
    \vec{J}^{\left(k-k'\right)}\left(\vec{x}_{0}\right)
    \left[\alpha_{i_{1}},\dots,\alpha_{i_{k'}}\right]_{\vec{x}_{0}}\left(\vec{x}\right)
    \,,
    \label{eq:chen_sol}
\end{align}
in terms of Chen iterated integrals~\cite{Chen:1977oja}:
\begin{align}
    \left[\alpha_{i_{1}},\hdots,\alpha_{i_{k}}\right]_{\vec{x}_{0}}(\vec{x})&=\int_{\gamma}\dlog\,\alpha_{i_{k}}(\vec{x}\,')\left[\alpha_{i_{1}},\dots,\alpha_{i_{k-1}}\right]_{\vec{x}_{0}}(\vec{x}\,')
    \,,
\end{align}
with $\left[\right]_{\vec{x}_{0}}=1$, and the integration kernels depending on the letters of the alphabet $\vec{\alpha}$ listed in \cref{eq:alpha}.

\subsection{Two-segment path and generalised polylogarithms}
\label{sec:two_segment}

\begin{figure}
    \centering
    \includegraphics[scale=0.85]{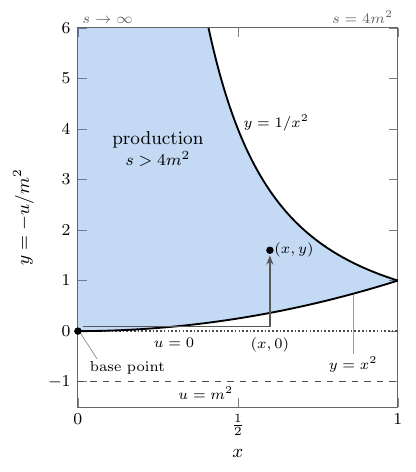}
    \caption{The $s$-channel production region in the variables $(x,y)$ of \cref{eq:xy}, with the two-segment path~\eqref{eq:fibration} (arrow) from the base point $(0,0)$ through $(x,0)$ to a target point $(x,y)$. Only $s=0$ and $u=\mt$ are branch points on the physical sheet; the Gram curve and the line $u=0$ are not, so the path may leave the physical region and cross them.}
    \label{fig:production_xy}
\end{figure}

We obtain the solution directly in the $s$-channel production region, $s>4\mt$, and continue it to the scattering regions afterwards (see \cref{fig:regions}). We use the variables:
\begin{align}
    s=\mt\,\frac{(1+x^2)^2}{x^2}
    \,,\qquad 
    u=-\mt\,y
    \,,
    \label{eq:xy}
\end{align}
with $0<x<1$ and $x^2\le y\le1/x^2$ (see \cref{fig:production_xy}). These variables rationalise $r_1=\mt(1-x^4)/x^2$, and in these variables the alphabet~\eqref{eq:alpha} is spanned by the nine letters
\begin{multline}
    \alpha_{xy} = 
    \left\{
    x\,,
    y\,,
    1+x^2\,,
    1-x^2\,,
    1+y\,,
    \right.\\\left.
    x^2-y\,,
    1-x^2y\,,
    1+x^2+x^4-x^2y\,,
    (1+x^2)^2+x^2(1+y)^2
    \right\}
    \,.
    \label{eq:alphaxy}
\end{multline}
Notice that the letters that depend on $y$ are linear in $y$, except the last one, which factorises as $[1+x^2+\iu x(1+y)] [1+x^2-\iu x(1+y)]$. Altogether they
vanish at the seven roots
\begin{align}
    y\in
    \left\{
    -1\,,
    0\,,
    x^2\,,
    \frac1{x^2}\,,
    1+x^2+\frac1{x^2}\,,
    -1\pm \iu \left(x+\frac{1}{x}\right)
    \right\}
    \,,
    \label{eq:yroots}
\end{align}
that respectively correspond to:
the threshold $u=\mt$, 
the line $u=0$, 
the Gram curve $tu=m^4$, 
the line $t=\mt$, 
and the new letter
$\alpha_{10}$. Likewise, on the line $y=0$ the letters reduce to
\begin{align}
    \left\{
    x\,, 
    1\pm x\,,
    1+x^2\,,
    1\pm x+x^2\,,
    1\pm \iu x+x^2
    \right\}
    \,,
    \label{eq:xalphabet}
\end{align}
whose roots are $0$, $\pm1$, $\pm \iu$, the primitive sixth roots of unity, and $\pm \iu\phi^{\pm1}$, with $\phi=(1+\sqrt5)/2$ the golden ratio.

Since the letters are linear, we choose  $\gamma$ of \cref{eq:chen_sol} to be a composition of two segments: 
\begin{align}
    \vec J(x,y;\epsilon)=\mathbb{P}_y(x;0\to y)\,\mathbb{P}_x(0\to x)\,\vec{J}(0,0;\epsilon)\,,
    \label{eq:fibration}
\end{align}
from the base point $(x,y)=(0,0)$, i.e.\ $s\to\infty$ and $u=0$, along the line $y=0$ to $(x,0)$, and then at fixed $x$ from $y=0$ to $y$ (see the arrow in \cref{fig:production_xy}). Along this path the Chen iterated integrals can be written as generalised polylogarithms (GPLs)~\cite{Goncharov:2001iea}. Let us remark that the base point is a singular point of the differential equation, so
the GPLs are regularised in $G(0;x)=\log x$, and $\vec{J}(0,0;\epsilon)$ are regularised constants.

\subsection{Boundary constants}
\label{sec:boundaries}

\begin{figure}
    \centering
    \includegraphics[width=\textwidth]{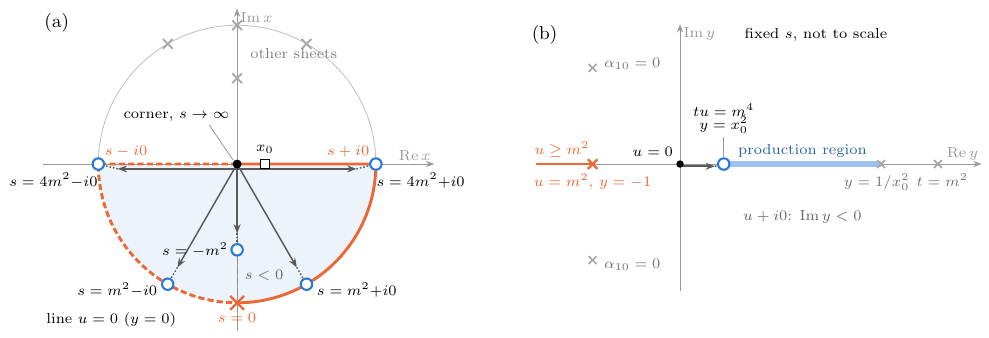}
    \caption{Points where the boundary constants are fixed (blue circles) and the straight paths along which the GPLs are evaluated (arrows; dotted: the regularised end). (a) The line $u=0$ in the $x$-plane: the shaded half disk is the production region, bounded by the cut $s>0$ ($s+\iu0$ solid, $s-\iu0$ dashed). (b) The $y$-plane at fixed $s$, not to scale. Orange: cuts and thresholds; grey crosses: letters on other sheets.}
    \label{fig:bc_paths}
\end{figure}

In order to get the boundary constants, we look at all unphysical threshold singularities that may appear in the analytic solution of the integrals. We do so by investigating the singular loci of the letters (the roots~\eqref{eq:yroots} at fixed $x$ and the roots of~\eqref{eq:xalphabet} on $y=0$) of the differential equation. We denote by $\vec C^{(k)}\equiv\vec J^{(k)}(0,0)$ the boundary constants of \cref{eq:fibration} at weight $k$. Close to a point $P$ where a letter $\alpha$ vanishes, the solution behaves as
\begin{align}
    \vec J\;\underset{\alpha\to0}{\simeq}\;\alpha^{\epsilon\mathbb{A}_P}\,\vec J_P
    \,,\qquad
    \vec J_P^{(k)}=\vec C^{(k)}+V_1(P)\,\vec C^{(k-1)}+\dots+V_k(P)\,\vec C^{(0)}
    \,,
    \label{eq:reg_value}
\end{align}
where $\mathbb{A}_P$ is the residue at $P$, $\vec J_P$ the regularised value on the limit, and $V_k(P)$ accounts for the transcendental weight $k$ functions (sum of GPLs) evaluated at $P$. The regularity conditions in the pseudo-thresholds become
\begin{align}
    \mathbb{A}_P\,\vec J_P^{(k)}=0\qquad\textup{at every order $k$,}
    \label{eq:regularity}
\end{align}
as done for the weight-zero vector in \cref{sec:grad_basis}. 

Since we fix the boundary constants in the physical region, all limits are taken on the physical sheet of the production region, $s+\iu 0$ and $u+\iu 0$, starting from the
base point along the paths of \cref{fig:bc_paths}. These are the limits:
\begin{itemize}
    \item $u\to0$ ($y=0$) for every $s$, with residue $\mathbb{A}_3$;
    \item on the line $u=0$: $s\to4\mt$ ($x=\pm1$, residue $2\mathbb{A}_4$), $s\to\mt$ ($x=e^{-\iu\pi/3}$, $e^{-2\iu\pi/3}$, residue $\mathbb{A}_6$) and $s\to-\mt$ ($x=-\iu/\phi$, residue $\mathbb{A}_{10}$). The first two lie on the $s$-channel cut, so we approach them from both sides, $s\pm \iu 0$;
    \item the Gram curve $tu=m^4$ at $s=676\mt/25$ ($x_0=1/5$), i.e.\ $y=x_0^2$, with residue $\mathbb{A}_7+\mathbb{A}_9$.
\end{itemize}
The letter $\alpha_8$ is singular only at $s\to\infty$, i.e.\ at the base point itself. Regularity at the other spurious points, the second root of the Gram determinant, $t=\mt$, and $\alpha_{10}=0$ holds automatically.

At order $\epsilon^k$, \cref{eq:regularity} at these points leaves 27 values for $\vec C^{(k)}$ free. They are fixed at order $\epsilon^{k+1}$. A single point gives nothing new at this order, since its condition is absorbed by $\vec C^{(k+1)}$. Subtracting the conditions at two points $P$, $P'$ with the same residue, instead, removes $\vec C^{(k+1)}$ and gives
\begin{align}
    \mathbb{A}_P\big[V_1(P)-V_1(P')\big]\vec C^{(k)}%
\end{align}
which is a known factor. For the two sides of the cut, $V_1(P)-V_1(P')$ is the discontinuity across $s>0$. The pair $s=4\mt\pm \iu 0$ fixes 25 values and the pair $s=\mt\pm \iu 0$ one more. This discontinuity does not exist for $s<0$, which is why the conditions must be imposed in the physical region. 

The last value is the normalisation, which we fix with $J_{19}$, a one-loop massive tadpole times a two-loop massless sunrise (with $\mt=1$):
\newcommand{\dgi}[1]{\vcenter{\hbox{\includegraphics[scale=0.5]{figs/topos/PL0_#1}}}}
\begin{align}
    J_{19}=\epsilon^3\,s\times
    \dgi{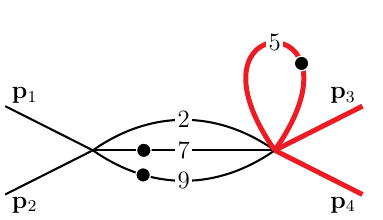}
    =
    \mathrm{e}^{\,3\epsilon\gamma_E}\,
    \frac{\Gamma(1+\epsilon)\,\Gamma(1-\epsilon)^3\,\Gamma(1+2\epsilon)}{\Gamma(1-3\epsilon)}\,(-s-\iu 0)^{-2\epsilon}
    \,.
\label{eq:sunrise_tadpole}
\end{align}

Weight by weight, the conditions form an overdetermined linear system for $\vec C^{(k+1)}$ and the 27 free values of $\vec C^{(k)}$. The entries of $V_j(P)$ are GPLs of weight up to $j$. We remove the GPLs whose leading letter is the end point by the shuffle regularisation $G(x_P;x_P)\to0$, and we extract trailing zeros as powers of $\log x_P$. We carry out the regularisation with our own code, evaluate the GPLs numerically with \textsc{GiNaC}~\cite{Vollinga:2004sn}, and identify every constant with the PSLQ algorithm~\cite{Ferguson:1999} as implemented in \textsc{PolyLogTools}~\cite{Duhr:2019tlz}.

Since several symbols vanish through weight six (\cref{sec:grad_basis}), we go one weight further and fix the constants through weight seven. Although the individual GPLs involve sixth roots of unity and the golden ratio, all constants through weight seven are multiple zeta values, i.e.\ they lie in $\mathbb{Q}[\iu\pi,\zeta_3,\zeta_5,\zeta_7]$. Through weight six this requires $8.6\times10^5$ GPLs of weight up to seven, and through weight seven $2.9\times10^6$ GPLs of weight up to eight. Evaluating this many GPLs is not practical for phenomenology, but it is needed only once, and the redundant
conditions of the overdetermined system provide many numerical checks of the constants.

As an example, take the top-sector integral
\begin{align}
    J_{25}=\epsilon^6\,s^3(\mt-u)\,\TOP{PL}[1,1,1,1,1,1,1,1,1,1,0,0,0,0,0]\,.
\end{align}
Its regularised value at the base point, $s\to\infty$ on $u=0$ ($x=y=0$), reads
\begin{align}
        J_{25}(0,0;\epsilon)
        &=
        -\frac{4}{45}
        -\frac{\iu\pi}{12}\,\epsilon
        -\frac{7\pi^2}{180}\,\epsilon^2
        +\left(\frac{103\,\zeta_3}{90}-\frac{13\iu\pi^3}{48}\right)\epsilon^3
        +\left(\frac{4441\pi^4}{10800}-\frac{\iu\pi\zeta_3}{12}\right)\epsilon^4
        \notag\\&~~~~
        +\left(\frac{1009\pi^2\zeta_3}{360}+\frac{1013\,\zeta_5}{25}-\frac{2923\iu\pi^5}{5760}\right)\epsilon^5
        \notag\\&~~~~
        +\left(\frac{1572337\pi^6}{1088640}+\frac{103\,\zeta_3^2}{45}-\frac{13\iu\pi^3\zeta_3}{48}-\frac{49i\pi\zeta_5}{20}\right)\epsilon^6
        \notag\\&~~~~
        +\left(\frac{240721\pi^4\zeta_3}{43200}+\frac{16681\pi^2\zeta_5}{150}+\frac{88519\,\zeta_7}{105}-\frac{1029859\iu\pi^7}{1451520}-\frac{\iu\pi\zeta_3^2}{24}\right)\epsilon^7
        \notag\\&~~~~
        +\mathcal{O}\left(\epsilon^8\right)
        .
\end{align}

\subsection{Grading of the functions}
\label{sec:grading_functions}

With all boundary constants at hand, the master integrals follow from \cref{eq:chen_sol} as Chen iterated integrals with base point $(s,u)=(\infty,0)$, and from \cref{eq:fibration} as GPLs.  For example, the top-sector integral $J_{25}$ (with $\mt=1$) reads
\begin{align}
    \begin{aligned}
        J_{25}={}&-\frac{4}{45}
        +\left(-\frac{\iu\pi}{12}+\frac{1}{12}[\alpha_2]+\frac{11}{30}[\alpha_5]\right)\epsilon
        \\
        &+\left(-\frac{7\pi^2}{180}+\frac{\iu\pi}{2}[\alpha_5]-\frac12[\alpha_2,\alpha_5]-\frac12[\alpha_5,\alpha_2]-\frac65[\alpha_5,\alpha_5]\right)\epsilon^2
        +\mathcal{O}\left(\epsilon^3\right)
        .
    \end{aligned}
\end{align}

The rotation $\vec W=\mathbb{G}\,\vec g$ of \cref{sec:grad_basis} was built from the symbol, but it grades the functions as well. The ``function" columns of \cref{tab:symbols} give the weight at which each integral starts once the boundary constants are included. These counts are properties of the functions, hence the same in every kinematic region. We verified them exactly on the GPL representations~\eqref{eq:fibration} and~\eqref{eq:fibrationbar}. The two ends of the table tell different stories. At low weight, a function can start before its symbol: in the graded basis, 61 functions start at weight two, against 4 symbols. At high weight, an integral that starts at weight six is finite in four dimensions, and a combination that starts at weight seven is even of $\mathcal O(\epsilon)$. In the following, we discuss the features of these integrals. 

\begin{figure}[tbp]
    \centering
    \begin{align*}
        r_1s^2\,\dgi{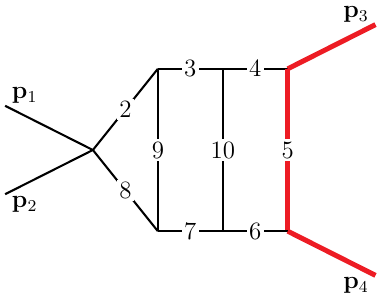}-r_1s\,\dgi{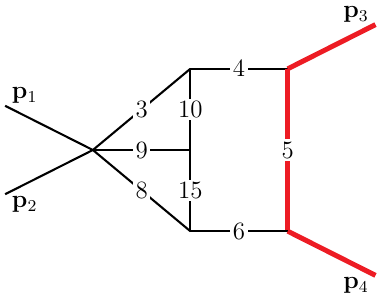}&=\mathcal O(\epsilon)\\
        r_1s\,\dgi{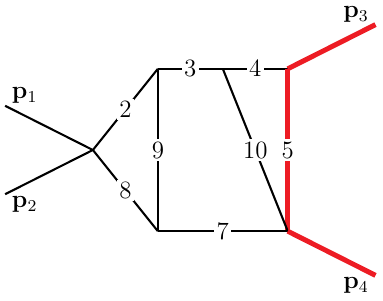}-r_1\,\dgi{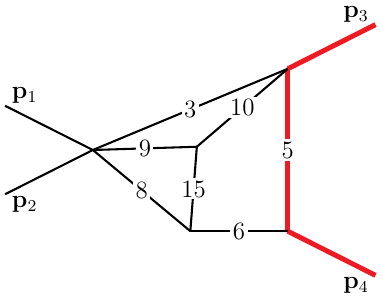}&=\mathcal O(\epsilon)\\
        r_1\,\dgi{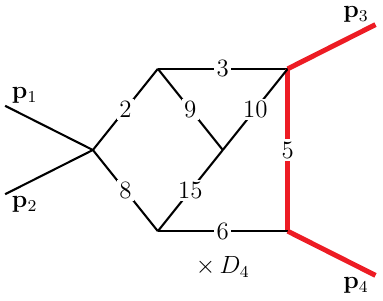}-r_1\,\dgi{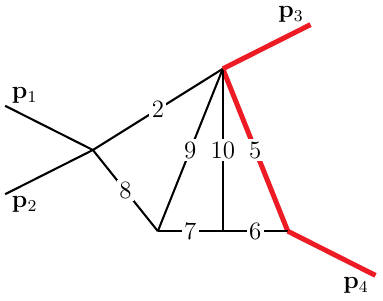}&=\mathcal O(\epsilon)\\
        r_1s\,\dgi{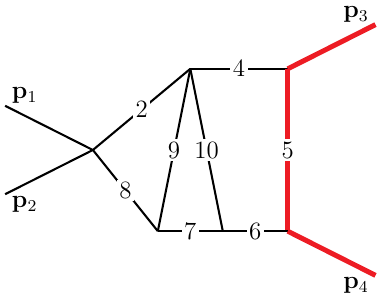}-r_1s\,\dgi{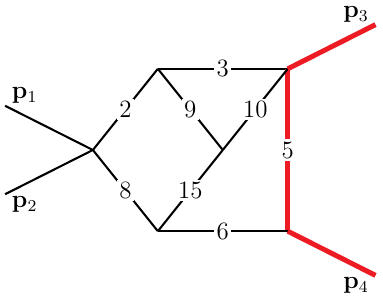}&=\mathcal O(\epsilon)\\
        r_1\,\dgi{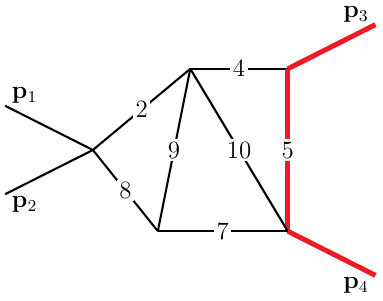}-r_1\,\dgi{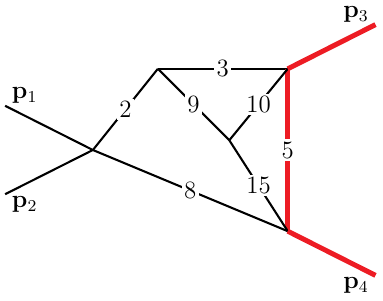}&=\mathcal O(\epsilon)
    \end{align*}
    \caption{The five pairs of finite master integrals that agree through weight six. With their prefactors, the two integrals of each pair differ only at $\mathcal{O}(\epsilon)$.}
    \label{fig:pairs}
\end{figure}

In the basis $\vec J$ we recognise 12 finite integrals at once, the masters that start at weight six. Ten are the three-point integrals of \cref{fig:pairs}, with $p_1$ and
$p_2$ at the same vertex. The other two are the four-point integral
\begin{align}
    \frac{J_{144}}{\epsilon^6} = (t-\mt)\,
    \dgi{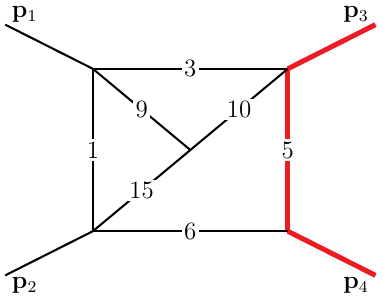}
    = \mathcal{O}\left(\epsilon^0\right)
    ,
\end{align}
and a difference of two four-point integrals, the second with a numerator,
\begin{align}
    \frac{J_{102}}{\epsilon^6} = r_1\left(
    \dgi{17205_a}-
    \dgi{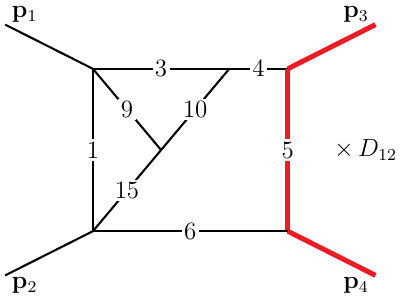}
    \right) = \mathcal{O}\left(\epsilon^0\right)
    .
\end{align}
Except for $J_{102}$, they are single Feynman integrals with seven to nine propagators. Being finite, these integrals can be evaluated independently, for instance with tropical Monte Carlo integration~\cite{Borinsky:2020rqs,Borinsky:2023jdv}. We do so for the ten scalar ones in \cref{sec:checks}.

The graded basis finds further combinations agreeing up to order $\epsilon^6$. The rotation mixes the masters, and 25 graded functions start at weight six: 25 independent combinations of Feynman integrals are finite in four dimensions, against the 12 masters above. The grading also goes one step further, to combinations that vanish through weight six. Only the weight-seven constants of \cref{sec:boundaries} show that these are not zero.

Five graded functions vanish even through weight six and start at weight seven. They span the five differences of \cref{fig:pairs}, whose members start at weight six each: two finite Feynman integrals that differ only at $\mathcal{O}(\epsilon)$. Since the amplitude is needed through $\mathcal{O}\left(\epsilon^0\right)$, i.e.\ through weight six of the canonical integrals, these combinations do not contribute, and the number of functions to be evaluated drops from 153 to 148. When computing the amplitude, we can therefore add these five relations to the IBP system, effectively removing such combinations from the amplitude. This simplification holds only through $\mathcal{O}\left(\epsilon^7\right)$: they are not identities in $D$ dimensions, and this operation is safe as long as their coefficients in the amplitude have poles of order at most $\epsilon^{-6}$, as assumed above. Relations of this kind, valid only
through $\mathcal{O}\left(\epsilon^0\right)$, are expected from Gram-determinant numerators that vanish in four dimensions~\cite{Gluza:2010ws}. We leave the derivation of these five relations to future work.

\subsection{Analytic continuation to other physical regions}
\label{sec:continuation}

The planar integrals depend on $s$ and $u$ only. Their thresholds are $s=0$ and $u=\mt$; $s=4\mt$ is not a threshold, since the family has a single massive line, and $u=0$ is regular. Both scattering regions of \cref{sec:ampli} have $s<0$, and
\begin{itemize}
    \item in the $t$-channel region $u<m^4/t<\mt$, so all integrals are below threshold and real. This includes the strip $0<u<m^4/t$ of \cref{fig:regions};
    \item in the $u$-channel region $u>\mt$, which requires $u+\iu 0$.
\end{itemize}
The crossed family, with $t \leftrightarrow u$, is obtained by evaluating the original set of functions but at $(s,t)$: it is real in the $u$-channel region and needs $t+\iu 0$ in the $t$-channel region. Since $\td s/\td x<0$ for $0<x<1$, the prescription $s+\iu 0$ corresponds to $x-\iu 0$. Continued with $\Imm s>0$, $x$ moves through the lower half of the unit disk (\cref{fig:bc_paths}a) to the negative imaginary axis:
\begin{align}
    x=-\iu\bar x
    \,,\qquad
    s=-\mt\,\frac{(1-\bar x^2)^2}{\bar x^2}
    \,,\qquad
    0<\bar x<1
    \,,
\end{align}
and $r_1=-\mt(1-\bar x^4)/\bar x^2$ changes sign, together with the masters normalised by it. Along this path only the GPLs in $x$ change. A GPL without trailing zeros is unchanged when its letters and its argument are rescaled by the same factor ($G(b_1,\dots,b_n;-\iu\bar x) = G(\iu b_1,\dots,\iu b_n;\bar x)$), so these become GPLs in $\bar x$, whose letters are those of \cref{eq:xalphabet} times $\iu$. The trailing zeros are powers of $\log x$, and $\log x=\log\bar x - \iu\pi/2$ on the path through the lower half disk. Near the base point the solution on $y=0$ has the form 
\begin{align}
    \vec J=\big(1+\mathcal O(x)\big)\,x^{\epsilon\mathbb{A}^x_0}\,\vec C\,,
\end{align}
with the residue $\mathbb{A}^x_0$ at $x=0$:
\begin{align}
    \mathbb{A}^x_0=-2\big(\mathbb{A}_2+\mathbb{A}_4+\mathbb{A}_6+\mathbb{A}_{10}\big)-4\,\mathbb{A}_8+4\,\mathbb{A}_9
    \,.
\end{align}
Hence, the phase $(-\iu)^{\epsilon\mathbb{A}^x_0}=e^{-\iu\pi\epsilon\mathbb{A}^x_0/2}$ can be reabsorbed into the constants. The representation for $s<0$ is therefore
\begin{align}
    \vec J(\bar x,y)=\mathbb{P}_y\big(x=-\iu\bar x;0\to y\big)\,\mathbb{P}_{\bar x}(0\to\bar x)\,\vec C_{\bar x}
    \,,\qquad
    \vec C_{\bar x}=e^{-\iu\pi\epsilon\,\mathbb{A}^x_0/2}\,\vec C
    \,.
    \label{eq:fibrationbar}
\end{align}
with $\vec C_{\bar x}$ real valued constants.%

In the variables $(\bar x,y)$ the alphabet~\eqref{eq:alphaxy} becomes
\begin{align}
    \begin{aligned}
        \alpha_{\bar{x}y} = 
        &\left\{
        \bar{x},\ y,\ 1-\bar{x}^2,\ 1+\bar{x}^2,\ 1+y,\ \bar{x}^2+y,\ 1+\bar{x}^2y,
        \right.\\&\left.
        1-\bar{x}^2+\bar{x}^4+\bar{x}^2y,\ 1-\bar{x}^2-\bar{x}(1+y),\ 1-\bar{x}^2+\bar{x}(1+y)
        \right\}
        .
    \end{aligned}
    \label{eq:alphaxbary}
\end{align}
All coefficients are now real: the last letter of~\eqref{eq:alphaxy}, which needed an $\iu$ to factorise, becomes $(1-\bar{x}^2)^2-\bar{x}^2(1+y)^2$ and splits into the last two letters. All letters are linear in $y$, and at fixed $\bar{x}$ they vanish at the seven real roots
\begin{align}
    y\in\
    \left\{-1,\ 0,\ -\bar{x}^2,\ -\frac1{\bar{x}^2},\ 1-\bar{x}^2-\frac1{\bar{x}^2},\ -1\pm\left(\frac1{\bar{x}}-\bar{x}\right)
    \right\}
    ,
    \label{eq:yrootsbar}
\end{align}
the images of~\eqref{eq:yroots}: the threshold $u=\mt$, the line $u=0$, the Gram curve, the line $t=\mt$ and the zeros of $\alpha_{10}$.

On the line $y=0$ the letters reduce to
\begin{align}
    \left\{
    \bar{x},\ 1\pm\bar{x},\ 1+\bar{x}^2,\ 1-\bar{x}^2+\bar{x}^4,\ 1\pm\bar{x}-\bar{x}^2
    \right\}
    ,
    \label{eq:xbaralphabet}
\end{align}
whose roots are $0$, $\pm1$, $\pm\iu$, $\pm e^{\pm\iu\pi/6}$ and $\pm\phi^{\pm1}$, i.e.\ the roots of~\eqref{eq:xalphabet} times $\iu$. On $0<\bar x<1$ the path meets only $\bar x=\phi^{-1}$ ($s=-\mt$); $\bar x=1$ is the threshold $s=0$, at the end of the range.

The only physical singularity on the path is the threshold $y=-1$ ($u=\mt$), reached in the $u$-channel region; with $u+\iu0$, it is the letter $-1+\iu0$. The other real roots that the path meets are not branch points on the physical sheet: the Gram curve, the line $t=\mt$, the zero of $\alpha_{10}$ that lies inside the $t$-channel region, and
$\bar x=\phi^{-1}$. Eqs.~\eqref{eq:fibration} and~\eqref{eq:fibrationbar} give the master integrals in all three physical regions, and we provide them in~\cite{zenodo}.

\subsection{Numerical checks}
\label{sec:checks}

We compared our results with \textsc{AMFlow}~\cite{Liu:2017jxz,Liu:2022chg} at five points with $\mt=1$, two in the production region and three in the scattering regions, listed in \cref{tab:checks}. At each point we evaluate the representation~\eqref{eq:fibration} in the production region, or~\eqref{eq:fibrationbar} in the scattering regions, of all 153 master integrals through weight six with \textsc{HandyG}~\cite{Naterop:2019xaf}, in double precision, and, to compare the CPU times, with \textsc{GiNaC}~\cite{Vollinga:2004sn} at 16 digits. Some care is needed in the scattering regions, where $y$ can be negative. Since both programs assume $y>0$, we use $G(\vec a;y)=G(-\vec a;-y)$ there, with the $\iu 0$ prescriptions of the letters reversed.

\begin{table}[t]
    \centering\small
    \begin{tabular}{llccccc}
        \toprule
 & & GPLs in & GPLs in & & \multicolumn{2}{c}{CPU time}\\
        \cmidrule(lr){6-7}
Region & Point $(s,u)$ & $x$ or $\bar x$ & $y$ & Digits & {\sc HandyG} & {\sc GiNaC}\\
        \midrule
\multirow{2}{*}{Production} & $P_{s;1}=(5,-7/4)$ & \multirow{2}{*}{$32\,940$} & \multirow{2}{*}{2357} & 10.9--15.8 & 8.4 min & 1.9 h\\
 & $P_{s;2}=(5,-3/2)$ & & & 11.5--15.8 & 8.5 min & 1.7 h\\
        \midrule
\multirow{3}{*}{Scattering} & $P_{t;1}=(-9/4,-2)$ & \multirow{3}{*}{$28\,486$} & \multirow{3}{*}{2357} & 12.6--15.5 & 6.0 min & 48 min\\
 & $P_{t;2}=(-9/4,1/5)$ & & & 12.6--15.7 & 0.9 s & 32 s\\
 & $P_{u;1}=(-9/4,5)$ & & & 12.3--15.5 & 53 min & 7.7 h\\
        \bottomrule
    \end{tabular}
    \caption{The \textsc{AMFlow} points: number of distinct GPLs through weight six in~\eqref{eq:fibration} (production region) or~\eqref{eq:fibrationbar} (scattering region), number of significant digits to which the GPL evaluation agrees with \textsc{AMFlow}, the same with both programs within $0.1$ digits, at orders $\epsilon^1,\dots,\epsilon^6$ relative to the largest master integral of each order, and CPU time of the evaluation of all GPLs with \textsc{HandyG} (double precision) and \textsc{GiNaC} (16 digits) on one core of an Apple M2 chip.}
    \label{tab:checks}
\end{table}

At all five points, all master integrals agree with \textsc{AMFlow} at every order in $\epsilon$ through weight six, to 11--16 significant digits depending on the order (\cref{tab:checks}). At $P_{s;1}$ and $P_{t;1}$ we also evaluate all GPLs with \textsc{GiNaC} at 100 digits.\footnote{With \textsc{GiNaC}, the $35\,297$ GPLs at $P_{s;1}$ take about $7$ CPU hours ($77\,\mathrm{min}$ on $8$ cores), $6.5$ of which for the evaluation of the 2357 GPLs in $y$ only. The $30\,843$ GPLs at $P_{t;1}$ take $2.9$ CPU hours ($22\,\mathrm{min}$ on eight cores).}
The master integrals agree with \textsc{AMFlow} to 57--76 significant digits at every order through weight
six. We use these values as boundary values in \cref{sec:numerics}.%

The CPU times in \cref{tab:checks} depend strongly on the point. A GPL $G(a_1,\dots,a_n;y)$ is given directly by a convergent series when $\lvert y\rvert<\lvert a_i\rvert$ for all its nonzero letters. Otherwise it must first be rewritten in terms of convergent ones, and at weight six this rewriting dominates the cost. At $P_{t;2}$, which lies between the line $u=0$ and the Gram curve, all nonzero roots~\eqref{eq:yrootsbar} satisfy this condition, and the $2357$ GPLs in $y$ take about $10\,\mathrm{ms}$ with \textsc{HandyG} and $0.6\,\mathrm{s}$ with \textsc{GiNaC}. On the contrary, at $P_{u;1}$ none does, and the evaluation time increases significantly.

As an independent check of the finite integrals of \cref{sec:grading_functions}, we evaluated the ten scalar ones with \textsc{FeynTrop}~\cite{Borinsky:2023jdv}, which integrates directly at physical kinematics, at the five \textsc{AMFlow} points and through $\mathcal O(\epsilon)$, i.e.\ at weights \emph{six and seven}. The five scalar integrals with seven propagators agree with the analytic results within the Monte Carlo errors, to $10^{-4}$--$10^{-3}$ at weight six and $10^{-3}$--$10^{-2}$ at weight seven, with $10^8$ samples. For the five scalar integrals with eight and nine propagators the Monte Carlo converges much more slowly, and the agreement is at the level of a few per cent. \textsc{FeynTrop} also confirms that the members of the pairs in \cref{fig:pairs} agree through weight six: their differences vanish at weight six within the errors, and for the pair with seven propagators the weight-seven value of the difference agrees with the analytic one to $0.1\%$.

\section{Numerical integration of the differential equations}
\label{sec:numerics}

The GPL representation of \cref{sec:solution} is exact, but its evaluation is expensive: through weight six it needs about $3.5\times10^4$ GPLs per phase-space point (cf.\ \cref{sec:checks}). We therefore also solve the differential equation of the functions $\vec W$ numerically, following the approach of~\cite{Pozzoli:2026eiu}. Since $\vec W$ satisfies a canonical differential equation with the letters~\eqref{eq:alpha} and the rational matrices $\widetilde{\mathbb{A}}_i=\mathbb{G}\mathbb{B}\,\mathbb{A}_i\,(\mathbb{G}\mathbb{B})^{-1}$, we have, order by order in $\epsilon$ (with $\mt=1$):
\begin{align}
    \td w_i^{(k)}=\sum_{l=2}^{10}\dlog\alpha_l\sum_{j}\big(\widetilde{\mathbb{A}}_l\big)_{ij}\,w_j^{(k-1)}
    \,.
    \label{eq:ode}
\end{align}
As in~\cite{Bonetti:2025vfd}, we integrate only the components that do not vanish, $w_i^{(k)}$ with $k_i\le k\le6$, where $k_i$ is the weight at which $W_i$ starts (see \cref{tab:symbols}). We have $523$ such functions, half of the $7\times153$ components of $\vec J$, which makes the evaluation $2.3$--$2.6$ times faster than with $\vec J$. We collect the functions into a vector $\vec w$, whose differential equation becomes
\begin{align}
    \frac{\td}{\td\lambda}\,\vec w(\lambda)=\Big[\sum_{l=2}^{10}c_l(\lambda)\,\mathbb{M}_l\Big]\,\vec w(\lambda)
    \,,\qquad
    c_l(\lambda)=\frac{\td\log\alpha_l\big(\vec x(\lambda)\big)}{\td\lambda}
    \,,
    \label{eq:ode_path}
\end{align}
along a path $\vec x(\lambda)$, with $\lambda\in[0,1]$, and the constant sparse matrices $\mathbb{M}_l$ hold the entries of $\widetilde{\mathbb{A}}_l$ that map $w_j^{(k-1)}$ to $w_i^{(k)}$. We solve \cref{eq:ode_path} in \textsc{Julia} with the explicit Runge--Kutta method \texttt{Tsit5()}~\cite{Tsitouras2011} of \texttt{OrdinaryDiffEq.jl}~\cite{Rackauckas2020,Rackauckas2019} in double precision, with an in-house implementation of~\cite{Pozzoli:2026eiu}, in which only the letters and the matrices $\mathbb{M}_l$ are specific to the integral family.

\subsection{Boundary point, path, and analytic continuation}

All evaluations start from the point $P_{s;1}$ in the production region, where we evaluate all master integrals expressed in terms of GPLs through \textsc{GiNaC} with 100 digits accuracy. To reach a target point $(s_f,u_f)$ we use a three-segment contour, as in~\cite{Pozzoli:2026eiu}: we lift the boundary point off the real axis, $s\to s+\iu\delta$ and $u\to u+\iu\delta$, move to the target with the imaginary parts fixed, and return to the real axis at the target. We take $\delta=10^{-2}\max(|s_0|,|s_f|)$, with $s_0$ the value of $s$ at the boundary point. This is the Feynman prescription $s+\iu0$, $u+\iu0$ of the planar integrals, the same as in \cref{sec:continuation}, and $r_1$ is continued along the contour.

The same contour connects the production region with both scattering regions: it passes the thresholds $s=0$ and $u=\mt$, and the branch point $s=4\mt$ of $r_1$, in the upper half planes, and returns to the real axis inside the target region. No separate analytic continuation is needed, in contrast to the GPL representation of \cref{sec:continuation}. Any point where the masters are known can serve as boundary point, and a boundary point inside the target region shortens the contour and avoids the thresholds. Besides $P_{s;1}$, we use the $t$-channel point $P_{t;1}$, where the masters are known from \textsc{GiNaC} at 100 digits. The run from $P_{s;1}$ reproduces them to $11.1$--$11.9$ digits per order.

\subsection{Error estimate}

We estimate the numerical error without a reference value, as in~\cite{Pozzoli:2026eiu}. The tolerances \texttt{reltol} and \texttt{abstol} of \texttt{Tsit5()} control only the error of each step, not the error accumulated at the end of the contour, which we estimate by comparing runs with different tolerances. Each target is integrated with the decreasing tolerances of \cref{tab:ladder}, and two consecutive results are compared. The target is accepted when they agree to $8$ significant digits in every order $\epsilon^1,\dots,\epsilon^6$, measured relative to the largest graded function of that order; we keep the tighter result. The looser run only serves as yardstick. Two further checks test this estimate:
\begin{itemize}
    \item At the four other \textsc{AMFlow} points of \cref{sec:checks}, the accepted results agree with \textsc{AMFlow} to $10.4$--$13.3$ digits per order, while the estimate gives $8.3$--$11.8$ digits.
    \item Two runs from different boundary points, $P_{s;1}$ and $P_{t;1}$, follow different contours. At all $3000$ points of the sample below they agree to at least $8.2$ digits in every order, with medians of $10.7$--$10.9$ digits in the three regions (\cref{fig:julia_bench1000}a).
\end{itemize}
The estimate is thus conservative by about two digits.

\begin{table}[t]
    \centering
    \begin{tabular}{clc}
        \toprule
Step & \texttt{reltol} / \texttt{abstol} & Accepted from $P_{s;1}$ (production / $t$ / $u$)\\
        \midrule
1 & $10^{-6}$ / $10^{-9}$ & --- \\
2 & $10^{-8}$ / $10^{-11}$ & $10.4\%$ / --- / --- \\
3 & $10^{-10}$ / $10^{-13}$ & $89.4\%$ / $91.6\%$ / $78.1\%$ \\
4 & $10^{-12}$ / $10^{-15}$ & $0.2\%$ / $8.4\%$ / $21.9\%$ \\
        \bottomrule
    \end{tabular}
    \caption{Tolerance ladder. A target is accepted at the first step whose result agrees with the previous one to $8$ digits in every order; the last column gives the fraction of the $1000$ points per region of \cref{tab:timing1000} accepted at each step, starting from $P_{s;1}$.}
\label{tab:ladder}
\end{table}

\subsection{Performance}

To test the performance and the stability of the evaluation in the whole physical region, we evaluate $1000$ random points in each region. $30\%$ of them lie in the bulk of the region, with $s$ up to $10^3\mt$ in production and $t$ or $u$ up to $50\,\mt$ in the scattering regions. The others lie close to the borders: at a relative distance $\delta\in[10^{-6},10^{-1}]$ (log-uniform) from the Gram curve or from $s=0$, close to the threshold, with $s-4\mt$ down to $10^{-5}\mt$, and in the corners where two borders meet, with $t-\mt$ or $u-\mt$ down to $10^{-4}\mt$. The phase space of the applications, $e^+e^-\to\mu^+\mu^-$ and, with $m$ the top-quark mass, $pp\to t\bar t$ in the production region, and electron-muon scattering, in the scattering regions, is thus included, and the sample comes much closer to the borders than these applications do.

\begin{figure}[t]
    \centering
    \includegraphics[width=\textwidth]{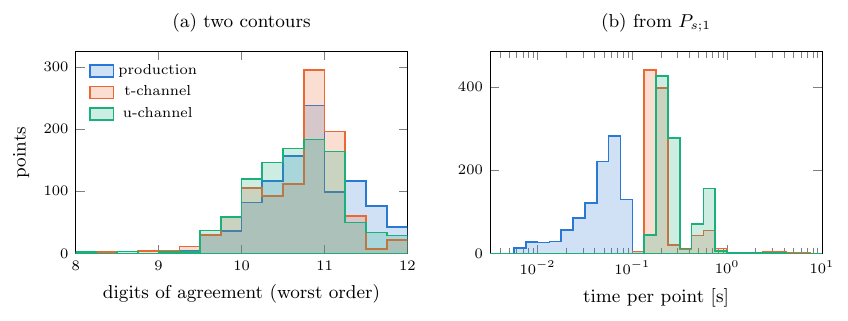}
    \caption{$1000$ random points per region, weighted towards the borders of the regions (\cref{tab:timing1000}). (a) Digits of agreement between the runs from $P_{s;1}$ and from $P_{t;1}$, at all $3000$ points (worst order $\epsilon^1,\dots,\epsilon^6$ per point). (b) Time per point from $P_{s;1}$, including the yardstick run. The 9 points above $3\,\mathrm{s}$ are corner points.}
    \label{fig:julia_bench1000}
\end{figure}

\Cref{tab:timing1000} and \cref{fig:julia_bench1000}b show the evaluation times on one core of an Apple M2 chip, including the yardstick run. Starting from $P_{s;1}$, a typical production point takes $0.05\,\mathrm{s}$ and a typical scattering point $0.2\,\mathrm{s}$. The factor of four comes from the longer contour into the scattering regions, which also passes close to the thresholds. Starting from $P_{t;1}$ instead, a $t$-channel point takes only $0.07\,\mathrm{s}$. Approaching the borders costs little: close to the Gram curve, to $s=0$ and to the threshold, every point is accepted from both boundary points, in less than $0.8\,\mathrm{s}$, and the two runs agree to $8.5$ digits or more. Only the corners, where two borders meet, are harder. There the median time is still about $0.2\,\mathrm{s}$, but a few points take up to $6\,\mathrm{s}$, and at two points with $|s|\simeq10^{-8}\,\mt$ round-off keeps the double-precision run from $P_{s;1}$ just below the required $8$ digits. Repeated in double-double arithmetic (\texttt{Double64} of \texttt{DoubleFloats.jl}~\cite{DoubleFloats}), these two points take about $25\,\mathrm{s}$ each and agree with the run from $P_{t;1}$ to $8.2$ digits or more, so that all $3000$ points are accepted from both boundary points. The whole sample takes $11\,\mathrm{min}$ from either boundary point. This is three to four orders of magnitude faster than the GPL representation, which at a generic point needs minutes to an hour with \textsc{HandyG} (\cref{tab:checks}), at a precision of $8$--$11$ digits.

\begin{table}[t]
    \centering
    {\small\setlength{\tabcolsep}{3pt}
    \begin{tabular}{ll ccc ccc c}
        \toprule
 & & \multicolumn{3}{c}{From $P_{s;1}$ (production)} & \multicolumn{3}{c}{From $P_{t;1}$ ($t$-channel)} & Two runs\\
\cmidrule(lr){3-5}\cmidrule(lr){6-8}\cmidrule(lr){9-9}
Region & Points & median & max & accepted & median & max & accepted & digits\\
        \midrule
Production & bulk (300)           & $0.05$ & $0.10$ & all & $0.11$ & $0.20$ & all & $9.4$ / $11.3$ \\
           & Gram (300)           & $0.05$ & $0.12$ & all & $0.15$ & $0.48$ & all & $8.5$ / $10.8$ \\
           & threshold (200)      & $0.05$ & $0.08$ & all & $0.19$ & $0.23$ & all & $9.8$ / $10.8$ \\
           & threshold+Gram (200) & $0.05$ & $0.11$ & all & $0.20$ & $0.55$ & all & $9.8$ / $10.6$ \\
           & all (1000)           & $0.05$ & $0.12$ & all & $0.18$ & $0.55$ & all & $8.5$ / $10.8$ \\
        \midrule
$t$-channel & bulk (300)          & $0.18$ & $0.47$ & all & $0.02$ & $0.12$ & all & $9.3$ / $10.6$ \\
           & $s\to0$ (250)        & $0.17$ & $0.63$ & all & $0.10$ & $0.56$ & all & $9.3$ / $10.9$ \\
           & Gram (250)           & $0.19$ & $0.60$ & all & $0.07$ & $0.18$ & all & $9.6$ / $10.7$ \\
           & corner (200)         & $0.23$ & $6.16$ & all$^\dagger$ & $0.20$ & $5.96$ & all & $8.2$ / $11.1$ \\
           & all (1000)           & $0.18$ & $6.16$ & all$^\dagger$ & $0.07$ & $5.96$ & all & $8.2$ / $10.9$ \\
        \midrule
$u$-channel & bulk (300)          & $0.23$ & $0.71$ & all & $0.22$ & $0.68$ & all & $9.7$ / $10.5$ \\
           & $s\to0$ (250)        & $0.24$ & $0.72$ & all & $0.29$ & $0.74$ & all & $10.1$ / $10.8$ \\
           & Gram (250)           & $0.47$ & $0.69$ & all & $0.22$ & $0.60$ & all & $9.6$ / $10.3$ \\
           & corner (200)         & $0.22$ & $3.99$ & all & $0.21$ & $2.96$ & all & $8.2$ / $11.1$ \\
           & all (1000)           & $0.24$ & $3.99$ & all & $0.25$ & $2.96$ & all & $8.2$ / $10.7$ \\
        \bottomrule
    \end{tabular}}
    \caption{Evaluation time per point in seconds (median and maximum, including the yardstick run) for $1000$ random points per region, split into the bulk and the points close to the borders (number of points in brackets), for the two boundary points. ``accepted'': points whose estimate reaches $8$ digits in the run from that boundary point. Last column: minimum and median digits of agreement between the runs from $P_{s;1}$ and from $P_{t;1}$ (worst order). $^\dagger$Including 2 corner points evaluated in double-double precision (see text).}
    \label{tab:timing1000}
\end{table}

\section{Conclusions}
\label{sec:conclusions}

In this paper, we analytically computed all master integrals of the three-loop planar
families with one massive propagator that enter the $\textup{N}^3\textup{LO}$ QED corrections to electron-muon scattering and to muon-pair production in electron-positron annihilation. 
We retain full dependence on the muon mass and neglect the electron mass.

We constructed a basis of 153 master integrals that satisfies a system of canonical differential equations with ten letters and a single square root. 
Using only the matrices of the differential equations, we split its largest coupled block, of 113 integrals, into closed subsystems of at most six functions. 
Using the symbol, we built a rational rotation to graded functions, each of which starts at a definite transcendental weight. 
In this basis, 25 functions start at weight six, and five combinations %
vanish through weight six. 
These do not contribute to the amplitude, reducing the number of functions to be evaluated from 153 to 148. 
The alphabet contains a letter that does not appear at one and two loops, entering the expression of a single master integral with seven propagators, from weight four on. 
We also derived adjacency relations among pairs and triplets of letters. 

We solved the differential equations in terms of Chen iterated integrals and, along a two-segment path, of GPLs. 
All boundary constants follow from the regularity conditions imposed in the physical region and from a single normalising integral, without numerical input. 
Through weight seven, they are written in terms of multiple zeta values. 
We continued the results from the production region to the scattering region. 
At five different phase-space points, the GPL representation agrees with \textsc{AMFlow} to 11--16 significant digits when evaluated with \textsc{HandyG} in double precision, and to 57--76 digits when evaluated with \textsc{GiNaC} at 100 digits. 
Independently, \textsc{FeynTrop} validates the ten finite scalar integrals at weights \emph{six and seven}.

For phenomenological applications, requiring the integrals to be evaluated at many different phase-space points, we integrate the differential equations of the graded functions numerically, in \textsc{Julia}. 
The contour crosses the thresholds in the complex plane, so no separate analytic continuation is needed. In a sample of $3000$ points that approach the borders of the physical regions down to relative distances of $10^{-6}$, every point is evaluated to 8--11 digits. 
A point takes typically $0.05$--$0.07\,\mathrm{s}$ if the boundary point lies in the same region, and about $0.2\,\mathrm{s}$ if the contour has to cross from one region into another. 
This is three to four orders of magnitude faster than the evaluation of the same expressions in terms of GPLs.

The integrals computed here are not specific to electron-muon scattering. 
They also describe muon-pair production at future $e^+e^-$ colliders and, taking $m$ as the top-quark mass, the Abelian-like contributions to top-pair production in quark-antiquark annihilation, $q\bar q\to t\bar t$. 
For electron-muon scattering, they constitute the first set of building blocks of the three-loop amplitude, which also requires the non-planar families and the families with more than one massive internal line. 
The new letter found here suggests that the remaining families contain further letters, and possibly geometries beyond polylogarithms~\cite{Buccioni:2026zva}. 
This does not affect the numerical strategy carried out in this work, which does not rely on a polylogarithmic representation and applies equally to differential equations that are polynomial in $\epsilon$. 
Once all families are available, the reduction of the amplitude to master integrals,
together with the fast numerical evaluation developed here, will provide the three-loop virtual corrections needed for $\textup{N}^3\textup{LO}$ predictions for MUonE.

\section*{Acknowledgments}

We are thankful to Gudrun Heinrich for allowing us to access the computational resources provided by the Institute for Theoretical Physics and the Institute for Theoretical Particle Physics at the Karlsruhe Institute of Technology, which were used to perform part of the calculations presented in this paper. 
We wish to thank Manoj Mandal, Pierpaolo Mastrolia and Jonathan Ronca for comments on the manuscript.
W.J.T.\ also wishes to thank Johannes Henn, Jungwon Lim and Georgios Papathanasiou for discussions on adjacency restrictions between letters.
We acknowledge the Mainz Institute for Theoretical Physics (MITP) of the Cluster of Excellence $\text{PRISMA}^+$ (Project ID 390831469) for its hospitality and support during the workshop \textit{The Evaluation of the Leading Hadronic Contribution to the Muon $g-2$: Consolidation of the MUonE Experiment and Recent Developments in Low Energy $e^+e^-$ Data}, where this project was initiated.

Bibliography collection, text proofreading, and parts of the numerical implementation were carried out with the assistance of AI agents, specifically ChatGPT-6 Astra and Claude Opus 5.5 via Claude Code.

M.B.\ is partially funded by the \textit{Fondazione Cassa di Risparmio di Padova e Rovigo} through a \textit{MSCA Seal of Excellence @UNIPD}, project ``MU3E -- MUonE @ N3LO: three-loop QED corrections to electron-muon scattering'', and acknowledges partial support from the \textit{Amplitudes} INFN research network.

W.J.T.\ is funded by MICIU/AEI/10.13039/501100011033 under grant No. PID2025-171348NB-I00 and the Ramón y Cajal contract RYC2024-050272-I (co-funded by FSE+).

\appendix
\section{Adjacency relations among products of three matrices}
\label{app:adjacency}

In this appendix, we list the eight linear relations among products of three matrices $\mathbb{B}_i$ of \cref{eq:Bmat} that are not displayed in \cref{sec:adjacency}. Together with those of \cref{sec:adjacency}, they give all 19 restrictions on triples of letters:
\begin{align}
    &\mathbb{B}_{2}\cdot\Big[(\mathbb{B}_{4}-\mathbb{B}_{6})\cdot\mathbb{B}_{8}-2\,\mathbb{B}_{8}\cdot\mathbb{B}_{1}\Big]=0\,,
    \\[4pt]
    &\mathbb{B}_{3}\cdot\Big[4\,\mathbb{B}_{1}\cdot\mathbb{B}_{1}-(4\mathbb{B}_{1}-\mathbb{B}_{4})\cdot\mathbb{B}_{4}-\mathbb{B}_{6}\cdot\mathbb{B}_{6}\Big]=0\,,
    \\[4pt]
    &\mathbb{B}_{3}\cdot\Big[(2\mathbb{B}_{1}-\mathbb{B}_{4})\cdot\mathbb{B}_{4}+(4\mathbb{B}_{1}-\mathbb{B}_{4}+2\mathbb{B}_{6})\cdot\mathbb{B}_{6}\Big]=0\,,
    \\[4pt]
    &\mathbb{B}_{3}\cdot\Big[2\,\mathbb{B}_{3}\cdot(2\mathbb{B}_{1}-\mathbb{B}_{4})+(6\mathbb{B}_{1}-\mathbb{B}_{3}-3\mathbb{B}_{4})\cdot\mathbb{B}_{6}+3\,\mathbb{B}_{8}\cdot\mathbb{B}_{8}\Big]=0\,,
    \\[4pt]
    &\Big[\mathbb{B}_{1}\cdot(2\mathbb{B}_{1}-3\mathbb{B}_{4}-2\mathbb{B}_{5}+3\mathbb{B}_{6})+\mathbb{B}_{4}\cdot(\mathbb{B}_{4}-2\mathbb{B}_{6})\notag\\&\qquad+\mathbb{B}_{5}\cdot(\mathbb{B}_{4}-2\mathbb{B}_{6})+\mathbb{B}_{6}\cdot(\mathbb{B}_{5}+\mathbb{B}_{6})-5\,\mathbb{B}_{9}\cdot\mathbb{B}_{6}\Big]\cdot\mathbb{B}_{5}=0\,,
    \\[4pt]
    &24\,\mathbb{B}_{1}\cdot\mathbb{B}_{6}\cdot\mathbb{B}_{8}-24\,\mathbb{B}_{2}\cdot\mathbb{B}_{6}\cdot\mathbb{B}_{8}-24\,\mathbb{B}_{3}\cdot\mathbb{B}_{6}\cdot\mathbb{B}_{7}\notag\\&+4\,\mathbb{B}_{3}\cdot(4\mathbb{B}_{1}-\mathbb{B}_{4}-11\mathbb{B}_{6})\cdot\mathbb{B}_{8}-4\,\mathbb{B}_{4}\cdot\mathbb{B}_{8}\cdot\mathbb{B}_{6}-8\,\mathbb{B}_{4}\cdot\mathbb{B}_{6}\cdot\mathbb{B}_{8}\notag\\&-2\,\mathbb{B}_{5}\cdot(\mathbb{B}_{4}-5\mathbb{B}_{6})\cdot\mathbb{B}_{7}-\mathbb{B}_{5}\cdot(3\mathbb{B}_{4}+2\mathbb{B}_{5}-27\mathbb{B}_{6})\cdot\mathbb{B}_{8}-24\,\mathbb{B}_{6}\cdot\mathbb{B}_{7}\cdot\mathbb{B}_{3}\notag\\&-8\,\mathbb{B}_{6}\cdot\mathbb{B}_{6}\cdot(3\mathbb{B}_{7}+5\mathbb{B}_{8})+48\,\mathbb{B}_{7}\cdot\mathbb{B}_{8}\cdot\mathbb{B}_{8}-8\,\mathbb{B}_{8}\cdot\mathbb{B}_{1}\cdot\mathbb{B}_{3}\notag\\&+24\,\mathbb{B}_{8}\cdot\mathbb{B}_{8}\cdot\mathbb{B}_{7}-4\,\mathbb{B}_{8}\cdot(12\mathbb{B}_{7}-13\mathbb{B}_{8})\cdot\mathbb{B}_{8}=0\,,
    \\[4pt]
    &16\,\mathbb{B}_{1}\cdot\mathbb{B}_{7}\cdot\mathbb{B}_{3}-8\,\mathbb{B}_{1}\cdot\mathbb{B}_{8}\cdot\mathbb{B}_{6}+24\,\mathbb{B}_{1}\cdot(\mathbb{B}_{1}-\mathbb{B}_{4}+\mathbb{B}_{6})\cdot\mathbb{B}_{7}\notag\\&+4\,\mathbb{B}_{1}\cdot(3\mathbb{B}_{1}-3\mathbb{B}_{4}+5\mathbb{B}_{6})\cdot\mathbb{B}_{8}+8\,\mathbb{B}_{3}\cdot(2\mathbb{B}_{1}-\mathbb{B}_{4}+\mathbb{B}_{6})\cdot(\mathbb{B}_{7}+\mathbb{B}_{8})\notag\\&-8\,\mathbb{B}_{4}\cdot\mathbb{B}_{7}\cdot\mathbb{B}_{3}+4\,\mathbb{B}_{4}\cdot\mathbb{B}_{8}\cdot\mathbb{B}_{6}+2\,\mathbb{B}_{4}\cdot(3\mathbb{B}_{4}-4\mathbb{B}_{5}-6\mathbb{B}_{6})\cdot\mathbb{B}_{7}\notag\\&+\mathbb{B}_{4}\cdot(3\mathbb{B}_{4}-10\mathbb{B}_{6})\cdot\mathbb{B}_{8}+3\,\mathbb{B}_{5}\cdot(2\mathbb{B}_{4}-3\mathbb{B}_{6})\cdot(2\mathbb{B}_{7}+\mathbb{B}_{8})\notag\\&+8\,\mathbb{B}_{6}\cdot\mathbb{B}_{7}\cdot\mathbb{B}_{3}-4\,\mathbb{B}_{6}\cdot\mathbb{B}_{8}\cdot\mathbb{B}_{6}+6\,\mathbb{B}_{6}\cdot\mathbb{B}_{6}\cdot\mathbb{B}_{7}\notag\\&-\mathbb{B}_{6}\cdot(18\mathbb{B}_{5}-7\mathbb{B}_{6})\cdot\mathbb{B}_{8}-15\,\mathbb{B}_{9}\cdot\mathbb{B}_{1}\cdot\mathbb{B}_{8}=0\,,
    \\[4pt]
    &12\,\mathbb{B}_{1}\cdot\mathbb{B}_{8}\cdot\mathbb{B}_{6}+8\,\mathbb{B}_{1}\cdot(6\mathbb{B}_{1}-6\mathbb{B}_{4}-\mathbb{B}_{5})\cdot\mathbb{B}_{7}\notag\\&+4\,\mathbb{B}_{1}\cdot(9\mathbb{B}_{1}-3\mathbb{B}_{2}-\mathbb{B}_{3}-9\mathbb{B}_{4})\cdot\mathbb{B}_{8}+12\,\mathbb{B}_{2}\cdot\mathbb{B}_{6}\cdot(2\mathbb{B}_{7}+\mathbb{B}_{8})\notag\\&+4\,\mathbb{B}_{3}\cdot(\mathbb{B}_{4}-\mathbb{B}_{6})\cdot\mathbb{B}_{8}-8\,\mathbb{B}_{4}\cdot\mathbb{B}_{8}\cdot\mathbb{B}_{6}+6\,\mathbb{B}_{4}\cdot(2\mathbb{B}_{4}-\mathbb{B}_{5})\cdot\mathbb{B}_{7}\notag\\&+\mathbb{B}_{4}\cdot(6\mathbb{B}_{2}+9\mathbb{B}_{4}+2\mathbb{B}_{6})\cdot\mathbb{B}_{8}+20\,\mathbb{B}_{5}\cdot(\mathbb{B}_{4}-2\mathbb{B}_{6})\cdot\mathbb{B}_{7}\notag\\&+\mathbb{B}_{5}\cdot(15\mathbb{B}_{4}-\mathbb{B}_{5}-24\mathbb{B}_{6})\cdot\mathbb{B}_{8}-12\,\mathbb{B}_{6}\cdot\mathbb{B}_{6}\cdot\mathbb{B}_{7}\notag\\&-\mathbb{B}_{6}\cdot(18\mathbb{B}_{2}+30\mathbb{B}_{5}+11\mathbb{B}_{6})\cdot\mathbb{B}_{8}-24\,\mathbb{B}_{7}\cdot\mathbb{B}_{8}\cdot(2\mathbb{B}_{7}+\mathbb{B}_{8})-4\,\mathbb{B}_{8}\cdot\mathbb{B}_{1}\cdot\mathbb{B}_{3}\notag\\&+48\,\mathbb{B}_{8}\cdot\mathbb{B}_{7}\cdot\mathbb{B}_{7}+8\,\mathbb{B}_{8}\cdot(3\mathbb{B}_{7}+\mathbb{B}_{8})\cdot\mathbb{B}_{8}=0\,.
\end{align}
The first five relations fix one of the two outer letters, and the last three fix none of them.

\bibliographystyle{JHEP}
\bibliography{Biblio}

\providecommand{\href}[2]{#2}\begingroup\raggedright\begin{thebibliography}{10}

\bibitem{Aoyama:2012wk}
T.~Aoyama, M.~Hayakawa, T.~Kinoshita and M.~Nio, \emph{{Complete Tenth-Order QED Contribution to the Muon g-2}}, \href{http://dx.doi.org/10.1103/PhysRevLett.109.111808}{\emph{Phys. Rev. Lett.} {\bf 109} (2012) 111808}, [\href{http://arxiv.org/abs/1205.5370}{{\tt 1205.5370}}].

\bibitem{Gnendiger:2013pva}
C.~Gnendiger, D.~St{\"o}ckinger and H.~St{\"o}ckinger-Kim, \emph{{The electroweak contributions to $(g-2)_\mu$ after the Higgs boson mass measurement}}, \href{http://dx.doi.org/10.1103/PhysRevD.88.053005}{\emph{Phys. Rev. D} {\bf 88} (2013) 053005}, [\href{http://arxiv.org/abs/1306.5546}{{\tt 1306.5546}}].

\bibitem{Borsanyi:2020mff}
S.~Borsanyi et~al., \emph{{Leading hadronic contribution to the muon magnetic moment from lattice QCD}}, \href{http://dx.doi.org/10.1038/s41586-021-03418-1}{\emph{Nature} {\bf 593} (2021) 51--55}, [\href{http://arxiv.org/abs/2002.12347}{{\tt 2002.12347}}].

\bibitem{Boccaletti:2024guq}
A.~Boccaletti et~al., \emph{{Hybrid calculation of hadronic vacuum polarization in muon g {\ensuremath{-}} 2 to 0.48{\%}}}, \href{http://dx.doi.org/10.1038/s41586-026-10449-z}{\emph{Nature} {\bf 653} (2026) 373--377}, [\href{http://arxiv.org/abs/2407.10913}{{\tt 2407.10913}}].

\bibitem{Colangelo:2015ama}
G.~Colangelo, M.~Hoferichter, M.~Procura and P.~Stoffer, \emph{{Dispersion relation for hadronic light-by-light scattering: theoretical foundations}}, \href{http://dx.doi.org/10.1007/JHEP09(2015)074}{\emph{JHEP} {\bf 09} (2015) 074}, [\href{http://arxiv.org/abs/1506.01386}{{\tt 1506.01386}}].

\bibitem{Aliberti:2025beg}
R.~Aliberti et~al., \emph{{The anomalous magnetic moment of the muon in the Standard Model: an update}}, \href{http://dx.doi.org/10.1016/j.physrep.2025.08.002}{\emph{Phys. Rept.} {\bf 1143} (2025) 1--158}, [\href{http://arxiv.org/abs/2505.21476}{{\tt 2505.21476}}].

\bibitem{CarloniCalame:2015obs}
C.~M. Carloni~Calame, M.~Passera, L.~Trentadue and G.~Venanzoni, \emph{{A new approach to evaluate the leading hadronic corrections to the muon $g$-2}}, \href{http://dx.doi.org/10.1016/j.physletb.2015.05.020}{\emph{Phys. Lett. B} {\bf 746} (2015) 325--329}, [\href{http://arxiv.org/abs/1504.02228}{{\tt 1504.02228}}].

\bibitem{MUonE:2016hru}
{\scshape MUonE} collaboration, G.~Abbiendi et~al., \emph{{Measuring the leading hadronic contribution to the muon g-2 via $\mu e$ scattering}}, \href{http://dx.doi.org/10.1140/epjc/s10052-017-4633-z}{\emph{Eur. Phys. J. C} {\bf 77} (2017) 139}, [\href{http://arxiv.org/abs/1609.08987}{{\tt 1609.08987}}].

\bibitem{MUonE:2019qlm}
{\scshape MUonE} collaboration, \emph{{Letter of Intent: the MUonE project}}, .

\bibitem{Banerjee:2020tdt}
P.~Banerjee et~al., \emph{{Theory for muon-electron scattering @ 10 ppm: A report of the MUonE theory initiative}}, \href{http://dx.doi.org/10.1140/epjc/s10052-020-8138-9}{\emph{Eur. Phys. J. C} {\bf 80} (2020) 591}, [\href{http://arxiv.org/abs/2004.13663}{{\tt 2004.13663}}].

\bibitem{Alacevich:2018vez}
M.~Alacevich, C.~M. Carloni~Calame, M.~Chiesa, G.~Montagna, O.~Nicrosini and F.~Piccinini, \emph{{Muon-electron scattering at NLO}}, \href{http://dx.doi.org/10.1007/JHEP02(2019)155}{\emph{JHEP} {\bf 02} (2019) 155}, [\href{http://arxiv.org/abs/1811.06743}{{\tt 1811.06743}}].

\bibitem{Mastrolia:2017pfy}
P.~Mastrolia, M.~Passera, A.~Primo and U.~Schubert, \emph{{Master integrals for the NNLO virtual corrections to $\mu e$ scattering in QED: the planar graphs}}, \href{http://dx.doi.org/10.1007/JHEP11(2017)198}{\emph{JHEP} {\bf 11} (2017) 198}, [\href{http://arxiv.org/abs/1709.07435}{{\tt 1709.07435}}].

\bibitem{DiVita:2018nnh}
S.~Di~Vita, S.~Laporta, P.~Mastrolia, A.~Primo and U.~Schubert, \emph{{Master integrals for the NNLO virtual corrections to $\mu e$ scattering in QED: the non-planar graphs}}, \href{http://dx.doi.org/10.1007/JHEP09(2018)016}{\emph{JHEP} {\bf 09} (2018) 016}, [\href{http://arxiv.org/abs/1806.08241}{{\tt 1806.08241}}].

\bibitem{Lee:2019lno}
R.~N. Lee and K.~T. Mingulov, \emph{{Master integrals for two-loop $C$-odd contribution to $e^+e^-\to \ell^+\ell^-$ process}},  \href{http://arxiv.org/abs/1901.04441}{{\tt 1901.04441}}.

\bibitem{Bonciani:2021okt}
R.~Bonciani, A.~Broggio, S.~Di~Vita, A.~Ferroglia, M.~K. Mandal, P.~Mastrolia, L.~Mattiazzi, A.~Primo, J.~Ronca, U.~Schubert, W.~J. Torres~Bobadilla and F.~Tramontano, \emph{{Two-Loop Four-Fermion Scattering Amplitude in QED}}, \href{http://dx.doi.org/10.1103/PhysRevLett.128.022002}{\emph{Phys. Rev. Lett.} {\bf 128} (2022) 022002}, [\href{http://arxiv.org/abs/2106.13179}{{\tt 2106.13179}}].

\bibitem{Lee:2024jvd}
R.~N. Lee, \emph{{Two-loop master integrals for $e^+e^-\to \mu^+\mu^-$ process with account of electron mass}}, \href{http://dx.doi.org/10.1007/JHEP02(2025)006}{\emph{JHEP} {\bf 02} (2025) 006}, [\href{http://arxiv.org/abs/2412.00793}{{\tt 2412.00793}}].

\bibitem{Gerasimov:2025pqf}
R.~E. Gerasimov, P.~A. Krachkov and R.~N. Lee, \emph{{Electron-positron annihilation into heavy leptons at two loops}}, \href{http://dx.doi.org/10.1007/JHEP08(2025)118}{\emph{JHEP} {\bf 08} (2025) 118}, [\href{http://arxiv.org/abs/2503.09245}{{\tt 2503.09245}}].

\bibitem{Gerasimov:2026zmh}
R.~E. Gerasimov, P.~A. Krachkov and R.~N. Lee, \emph{{Radiative correction to the charge asymmetry in $e^+e^-\to \mu^+\mu^-$ process}}, \href{http://dx.doi.org/10.1007/JHEP10(2026)260}{\emph{JHEP} {\bf 10} (2026) 260}, [\href{http://arxiv.org/abs/2605.14753}{{\tt 2605.14753}}].

\bibitem{Penin:2005eh}
A.~A. Penin, \emph{{Two-loop photonic corrections to massive Bhabha scattering}}, \href{http://dx.doi.org/10.1016/j.nuclphysb.2005.11.016}{\emph{Nucl. Phys. B} {\bf 734} (2006) 185--202}, [\href{http://arxiv.org/abs/hep-ph/0508127}{{\tt hep-ph/0508127}}].

\bibitem{Becher:2007cu}
T.~Becher and K.~Melnikov, \emph{{Two-loop QED corrections to Bhabha scattering}}, \href{http://dx.doi.org/10.1088/1126-6708/2007/06/084}{\emph{JHEP} {\bf 06} (2007) 084}, [\href{http://arxiv.org/abs/0704.3582}{{\tt 0704.3582}}].

\bibitem{Engel:2018fsb}
T.~Engel, C.~Gnendiger, A.~Signer and Y.~Ulrich, \emph{{Small-mass effects in heavy-to-light form factors}}, \href{http://dx.doi.org/10.1007/JHEP02(2019)118}{\emph{JHEP} {\bf 02} (2019) 118}, [\href{http://arxiv.org/abs/1811.06461}{{\tt 1811.06461}}].

\bibitem{Broggio:2022htr}
A.~Broggio, T.~Engel, A.~Ferroglia, M.~K. Mandal, P.~Mastrolia, M.~Rocco, J.~Ronca, A.~Signer, W.~J. Torres~Bobadilla, Y.~Ulrich and M.~Zoller, \emph{{Muon-electron scattering at NNLO}}, \href{http://dx.doi.org/10.1007/JHEP01(2023)112}{\emph{JHEP} {\bf 01} (2023) 112}, [\href{http://arxiv.org/abs/2212.06481}{{\tt 2212.06481}}].

\bibitem{Fael:2022rgm}
M.~Fael, F.~Lange, K.~Sch{\"o}nwald and M.~Steinhauser, \emph{{Massive Vector Form Factors to Three Loops}}, \href{http://dx.doi.org/10.1103/PhysRevLett.128.172003}{\emph{Phys. Rev. Lett.} {\bf 128} (2022) 172003}, [\href{http://arxiv.org/abs/2202.05276}{{\tt 2202.05276}}].

\bibitem{Fael:2022miw}
M.~Fael, F.~Lange, K.~Sch{\"o}nwald and M.~Steinhauser, \emph{{Singlet and nonsinglet three-loop massive form factors}}, \href{http://dx.doi.org/10.1103/PhysRevD.106.034029}{\emph{Phys. Rev. D} {\bf 106} (2022) 034029}, [\href{http://arxiv.org/abs/2207.00027}{{\tt 2207.00027}}].

\bibitem{Crisanti:2026luo}
G.~Crisanti, T.~Dave, P.~Mastrolia, J.~Ronca, S.~Smith and W.~J. Torres~Bobadilla, \emph{{Three-loop helicity amplitudes of four-lepton scattering in QED}}, \href{http://dx.doi.org/10.1016/j.physletb.2026.140580}{\emph{Phys. Lett. B} {\bf 879} (2026) 140580}, [\href{http://arxiv.org/abs/2602.10807}{{\tt 2602.10807}}].

\bibitem{Price:2025pru}
A.~Price, \emph{{Precise predictions for $\mu^\pm e^{-} \rightarrow \mu^\pm e^{-}$ at the MUonE experiment}}, \href{http://dx.doi.org/10.1007/JHEP03(2026)070}{\emph{JHEP} {\bf 03} (2026) 070}, [\href{http://arxiv.org/abs/2512.14431}{{\tt 2512.14431}}].

\bibitem{Henn:2013pwa}
J.~M. Henn, \emph{{Multiloop integrals in dimensional regularization made simple}}, \href{http://dx.doi.org/10.1103/PhysRevLett.110.251601}{\emph{Phys. Rev. Lett.} {\bf 110} (2013) 251601}, [\href{http://arxiv.org/abs/1304.1806}{{\tt 1304.1806}}].

\bibitem{Chicherin:2021dyp}
D.~Chicherin, V.~Sotnikov and S.~Zoia, \emph{{Pentagon functions for one-mass planar scattering amplitudes}}, \href{http://dx.doi.org/10.1007/JHEP01(2022)096}{\emph{JHEP} {\bf 01} (2022) 096}, [\href{http://arxiv.org/abs/2110.10111}{{\tt 2110.10111}}].

\bibitem{Gehrmann:2024tds}
T.~Gehrmann, J.~Henn, P.~Jakub{\v{c}}{\'\i}k, J.~Lim, C.~C. Mella, N.~Syrrakos, L.~Tancredi and W.~J. Torres~Bobadilla, \emph{{Graded transcendental functions: an application to four-point amplitudes with one off-shell leg}}, \href{http://dx.doi.org/10.1007/JHEP12(2024)215}{\emph{JHEP} {\bf 12} (2024) 215}, [\href{http://arxiv.org/abs/2410.19088}{{\tt 2410.19088}}].

\bibitem{Chen:1977oja}
K.-T. Chen, \emph{{Iterated path integrals}}, \href{http://dx.doi.org/10.1090/S0002-9904-1977-14320-6}{\emph{Bull. Am. Math. Soc.} {\bf 83} (1977) 831--879}.

\bibitem{Gehrmann:2001jv}
T.~Gehrmann and E.~Remiddi, \emph{{Numerical evaluation of two-dimensional harmonic polylogarithms}}, \href{http://dx.doi.org/10.1016/S0010-4655(02)00139-X}{\emph{Comput. Phys. Commun.} {\bf 144} (2002) 200--223}, [\href{http://arxiv.org/abs/hep-ph/0111255}{{\tt hep-ph/0111255}}].

\bibitem{Goncharov:2010jf}
A.~B. Goncharov, M.~Spradlin, C.~Vergu and A.~Volovich, \emph{{Classical Polylogarithms for Amplitudes and Wilson Loops}}, \href{http://dx.doi.org/10.1103/PhysRevLett.105.151605}{\emph{Phys. Rev. Lett.} {\bf 105} (2010) 151605}, [\href{http://arxiv.org/abs/1006.5703}{{\tt 1006.5703}}].

\bibitem{Liu:2017jxz}
X.~Liu, Y.-Q. Ma and C.-Y. Wang, \emph{{A Systematic and Efficient Method to Compute Multi-loop Master Integrals}}, \href{http://dx.doi.org/10.1016/j.physletb.2018.02.026}{\emph{Phys. Lett. B} {\bf 779} (2018) 353--357}, [\href{http://arxiv.org/abs/1711.09572}{{\tt 1711.09572}}].

\bibitem{Liu:2022chg}
X.~Liu and Y.-Q. Ma, \emph{{AMFlow: A Mathematica package for Feynman integrals computation via auxiliary mass flow}}, \href{http://dx.doi.org/10.1016/j.cpc.2022.108565}{\emph{Comput. Phys. Commun.} {\bf 283} (2023) 108565}, [\href{http://arxiv.org/abs/2201.11669}{{\tt 2201.11669}}].

\bibitem{Borinsky:2020rqs}
M.~Borinsky, \emph{{Tropical Monte Carlo quadrature for Feynman integrals}}, \href{http://dx.doi.org/10.4171/aihpd/158}{\emph{Ann. Inst. H. Poincare D Comb. Phys. Interact.} {\bf 10} (2023) 635--685}, [\href{http://arxiv.org/abs/2008.12310}{{\tt 2008.12310}}].

\bibitem{Borinsky:2023jdv}
M.~Borinsky, H.~J. Munch and F.~Tellander, \emph{{Tropical Feynman integration in the Minkowski regime}}, \href{http://dx.doi.org/10.1016/j.cpc.2023.108874}{\emph{Comput. Phys. Commun.} {\bf 292} (2023) 108874}, [\href{http://arxiv.org/abs/2302.08955}{{\tt 2302.08955}}].

\bibitem{Caron-Huot:2014lda}
S.~Caron-Huot and J.~M. Henn, \emph{{Iterative structure of finite loop integrals}}, \href{http://dx.doi.org/10.1007/JHEP06(2014)114}{\emph{JHEP} {\bf 06} (2014) 114}, [\href{http://arxiv.org/abs/1404.2922}{{\tt 1404.2922}}].

\bibitem{Pozzoli:2026eiu}
M.~Pozzoli and W.~J. Torres~Bobadilla, \emph{{First look at the evaluation of two-loop Feynman integrals for radiative return processes}},  \href{http://arxiv.org/abs/2607.03343}{{\tt 2607.03343}}.

\bibitem{Janot:2015gjr}
P.~Janot, \emph{{Direct measurement of $\alpha_{QED}(m_{Z}^{2})$ at the FCC-ee}}, \href{http://dx.doi.org/10.1007/JHEP02(2016)053}{\emph{JHEP} {\bf 02} (2016) 053}, [\href{http://arxiv.org/abs/1512.05544}{{\tt 1512.05544}}].

\bibitem{Jadach:2018lwm}
S.~Jadach and S.~Yost, \emph{{QED Interference in Charge Asymmetry Near the Z Resonance at Future Electron-Positron Colliders}}, \href{http://dx.doi.org/10.1103/PhysRevD.100.013002}{\emph{Phys. Rev. D} {\bf 100} (2019) 013002}, [\href{http://arxiv.org/abs/1801.08611}{{\tt 1801.08611}}].

\bibitem{Jadach:2019bye}
S.~Jadach and M.~Skrzypek, \emph{{QED challenges at FCC-ee precision measurements}}, \href{http://dx.doi.org/10.1140/epjc/s10052-019-7255-9}{\emph{Eur. Phys. J. C} {\bf 79} (2019) 756}, [\href{http://arxiv.org/abs/1903.09895}{{\tt 1903.09895}}].

\bibitem{zenodo}
M.~Bonetti and W.~J. Torres~Bobadilla, \emph{{Ancillary files for ``Three-loop planar Feynman integrals for $e e \to \mu \mu$ and $e \mu \to e \mu$ with one massive internal line''}},  Dec., 2026.
\newblock \href{https://doi.org/10.5281/zenodo.24780458}{10.5281/zenodo.24780458}.

\bibitem{Henn:2020lye}
J.~Henn, B.~Mistlberger, V.~A. Smirnov and P.~Wasser, \emph{{Constructing d-log integrands and computing master integrals for three-loop four-particle scattering}}, \href{http://dx.doi.org/10.1007/JHEP04(2020)167}{\emph{JHEP} {\bf 04} (2020) 167}, [\href{http://arxiv.org/abs/2002.09492}{{\tt 2002.09492}}].

\bibitem{Kleiss:1985yh}
R.~Kleiss and W.~J. Stirling, \emph{{Spinor Techniques for Calculating p anti-p ---{\ensuremath{>}} W+- / Z0 + Jets}}, \href{http://dx.doi.org/10.1016/0550-3213(85)90285-8}{\emph{Nucl. Phys. B} {\bf 262} (1985) 235--262}.

\bibitem{Dixon:2013uaa}
L.~J. Dixon, \emph{{A brief introduction to modern amplitude methods}},  in \emph{{Theoretical Advanced Study Institute in Elementary Particle Physics}: {Particle Physics: The Higgs Boson and Beyond}}, pp.~31--67, 2014.
\newblock \href{http://arxiv.org/abs/1310.5353}{{\tt 1310.5353}}.
\newblock \href{http://dx.doi.org/10.5170/CERN-2014-008.31}{DOI}.

\bibitem{Flieger:2022xyq}
W.~Flieger and W.~J. Torres~Bobadilla, \emph{{Landau and leading singularities in arbitrary space-time dimensions}}, \href{http://dx.doi.org/10.1140/epjp/s13360-024-05796-7}{\emph{Eur. Phys. J. Plus} {\bf 139} (2024) 1022}, [\href{http://arxiv.org/abs/2210.09872}{{\tt 2210.09872}}].

\bibitem{Meyer:2016slj}
C.~Meyer, \emph{{Transforming differential equations of multi-loop Feynman integrals into canonical form}}, \href{http://dx.doi.org/10.1007/JHEP04(2017)006}{\emph{JHEP} {\bf 04} (2017) 006}, [\href{http://arxiv.org/abs/1611.01087}{{\tt 1611.01087}}].

\bibitem{Meyer:2017joq}
C.~Meyer, \emph{{Algorithmic transformation of multi-loop master integrals to a canonical basis with CANONICA}}, \href{http://dx.doi.org/10.1016/j.cpc.2017.09.014}{\emph{Comput. Phys. Commun.} {\bf 222} (2018) 295--312}, [\href{http://arxiv.org/abs/1705.06252}{{\tt 1705.06252}}].

\bibitem{Lee:2012cn}
R.~N. Lee, \emph{{Presenting LiteRed: a tool for the Loop InTEgrals REDuction}},  \href{http://arxiv.org/abs/1212.2685}{{\tt 1212.2685}}.

\bibitem{Peraro:2019svx}
T.~Peraro, \emph{{$\text{FiniteFlow}$: multivariate functional reconstruction using finite fields and dataflow graphs}}, \href{http://dx.doi.org/10.1007/JHEP07(2019)031}{\emph{JHEP} {\bf 07} (2019) 031}, [\href{http://arxiv.org/abs/1905.08019}{{\tt 1905.08019}}].

\bibitem{Chicherin:2020umh}
D.~Chicherin, J.~M. Henn and G.~Papathanasiou, \emph{{Cluster algebras for Feynman integrals}}, \href{http://dx.doi.org/10.1103/PhysRevLett.126.091603}{\emph{Phys. Rev. Lett.} {\bf 126} (2021) 091603}, [\href{http://arxiv.org/abs/2012.12285}{{\tt 2012.12285}}].

\bibitem{Dixon:2022rse}
L.~J. Dixon, O.~Gurdogan, A.~J. McLeod and M.~Wilhelm, \emph{{Bootstrapping a stress-tensor form factor through eight loops}}, \href{http://dx.doi.org/10.1007/JHEP07(2022)153}{\emph{JHEP} {\bf 07} (2022) 153}, [\href{http://arxiv.org/abs/2204.11901}{{\tt 2204.11901}}].

\bibitem{Henn:2024ngj}
J.~M. Henn, A.~Matija{\v{s}}i{\'c}, J.~Miczajka, T.~Peraro, Y.~Xu and Y.~Zhang, \emph{{A computation of two-loop six-point Feynman integrals in dimensional regularization}}, \href{http://dx.doi.org/10.1007/JHEP08(2024)027}{\emph{JHEP} {\bf 08} (2024) 027}, [\href{http://arxiv.org/abs/2403.19742}{{\tt 2403.19742}}].

\bibitem{Aliaj:2024zgp}
R.~Aliaj and G.~Papathanasiou, \emph{{An exceptional cluster algebra for Higgs plus jet production}}, \href{http://dx.doi.org/10.1007/JHEP01(2025)197}{\emph{JHEP} {\bf 01} (2025) 197}, [\href{http://arxiv.org/abs/2408.14544}{{\tt 2408.14544}}].

\bibitem{Jiang:2024eaj}
X.~Jiang, J.~Liu, X.~Xu and L.~L. Yang, \emph{{Symbol letters of Feynman integrals from Gram determinants}}, \href{http://dx.doi.org/10.1016/j.physletb.2025.139443}{\emph{Phys. Lett. B} {\bf 864} (2025) 139443}, [\href{http://arxiv.org/abs/2401.07632}{{\tt 2401.07632}}].

\bibitem{Correia:2025wtb}
M.~Correia, M.~Giroux and S.~Mizera, \emph{{SOFIA: Singularities of Feynman integrals automatized}}, \href{http://dx.doi.org/10.1016/j.cpc.2025.109970}{\emph{Comput. Phys. Commun.} {\bf 320} (2026) 109970}, [\href{http://arxiv.org/abs/2503.16601}{{\tt 2503.16601}}].

\bibitem{Goncharov:2001iea}
A.~B. Goncharov, \emph{{Multiple polylogarithms and mixed Tate motives}},  \href{http://arxiv.org/abs/math/0103059}{{\tt math/0103059}}.

\bibitem{Vollinga:2004sn}
J.~Vollinga and S.~Weinzierl, \emph{{Numerical evaluation of multiple polylogarithms}}, \href{http://dx.doi.org/10.1016/j.cpc.2004.12.009}{\emph{Comput. Phys. Commun.} {\bf 167} (2005) 177}, [\href{http://arxiv.org/abs/hep-ph/0410259}{{\tt hep-ph/0410259}}].

\bibitem{Ferguson:1999}
H.~R.~P. Ferguson, D.~H. Bailey and S.~Arno, \emph{{Analysis of PSLQ, an integer relation finding algorithm}}, \href{http://dx.doi.org/10.1090/S0025-5718-99-00995-3}{\emph{Math. Comput.} {\bf 68} (1999) 351--369}.

\bibitem{Duhr:2019tlz}
C.~Duhr and F.~Dulat, \emph{{PolyLogTools {\textemdash} polylogs for the masses}}, \href{http://dx.doi.org/10.1007/JHEP08(2019)135}{\emph{JHEP} {\bf 08} (2019) 135}, [\href{http://arxiv.org/abs/1904.07279}{{\tt 1904.07279}}].

\bibitem{Gluza:2010ws}
J.~Gluza, K.~Kajda and D.~A. Kosower, \emph{{Towards a Basis for Planar Two-Loop Integrals}}, \href{http://dx.doi.org/10.1103/PhysRevD.83.045012}{\emph{Phys. Rev. D} {\bf 83} (2011) 045012}, [\href{http://arxiv.org/abs/1009.0472}{{\tt 1009.0472}}].

\bibitem{Naterop:2019xaf}
L.~Naterop, A.~Signer and Y.~Ulrich, \emph{{handyG {\textemdash}Rapid numerical evaluation of generalised polylogarithms in Fortran}}, \href{http://dx.doi.org/10.1016/j.cpc.2020.107165}{\emph{Comput. Phys. Commun.} {\bf 253} (2020) 107165}, [\href{http://arxiv.org/abs/1909.01656}{{\tt 1909.01656}}].

\bibitem{Bonetti:2025vfd}
M.~Bonetti, P.~Rendler and W.~J. Torres~Bobadilla, \emph{{Two-loop light-quark Electroweak corrections to Higgs boson pair production in gluon fusion}}, \href{http://dx.doi.org/10.1007/JHEP07(2025)024}{\emph{JHEP} {\bf 07} (2025) 024}, [\href{http://arxiv.org/abs/2503.16620}{{\tt 2503.16620}}].

\bibitem{Tsitouras2011}
C.~Tsitouras, \emph{Runge--kutta pairs of order 5(4) satisfying only the first column simplifying assumption}, \href{http://dx.doi.org/10.1016/j.camwa.2011.06.002}{\emph{Computers \& Mathematics with Applications} {\bf 62} (2011) 770--775}.

\bibitem{Rackauckas2020}
C.~Rackauckas and Q.~Nie, \emph{Differentialequations.jl -- a performant and feature-rich ecosystem for solving differential equations in julia}, \href{http://dx.doi.org/10.5334/jors.151}{\emph{Journal of Open Research Software} {\bf 5} (2017) 15}.

\bibitem{Rackauckas2019}
C.~Rackauckas and Q.~Nie, \emph{Confederated modular differential equation apis for accelerated algorithm development and benchmarking}, \href{http://dx.doi.org/10.1016/j.advengsoft.2019.03.009}{\emph{Advances in Engineering Software} {\bf 132} (2019) 1--6}.

\bibitem{DoubleFloats}
J.~Sarnoff et~al., ``{DoubleFloats.jl}.'' \url{https://github.com/JuliaMath/DoubleFloats.jl}.

\bibitem{Buccioni:2026zva}
F.~Buccioni, C.~Nega, B.~Sauer, L.~Tancredi and F.~J. Wagner, \emph{{Analytic two-loop corrections to top-quark pair production at hadron colliders}},  \href{http://arxiv.org/abs/2610.32543}{{\tt 2610.32543}}.

\end{thebibliography}\endgroup

\end{document}